\documentclass{article}
\usepackage{arxiv}
\usepackage[utf8]{inputenc}
\usepackage[T1]{fontenc}
\usepackage{graphicx}
\usepackage{multirow}
\usepackage{amsmath,amssymb,amsfonts}
\usepackage{amsthm}
\usepackage{mathrsfs}
\usepackage[title]{appendix}
\usepackage{xcolor}
\usepackage{textcomp}
\usepackage{booktabs}
\usepackage{mathtools}
\usepackage{enumitem}
\usepackage{latexsym}
\usepackage{url}
\newcounter{algoctr}
\newenvironment{myalgo}[1]{%
	\refstepcounter{algoctr}%
	\par\medskip\noindent%
	\begin{minipage}{\linewidth}\small%
		\hrule height .7pt\vspace{3pt}%
		\textbf{Algorithm~\thealgoctr.}~#1%
		\vspace{3pt}\hrule\vspace{5pt}%
		\begin{list}{\textbf{\arabic{algostep}:}}{%
				\usecounter{algostep}%
				\setlength{\leftmargin}{2.4em}%
				\setlength{\itemsep}{2pt}\setlength{\parsep}{0pt}%
			}%
		}{%
		\end{list}\vspace{3pt}\hrule height .7pt%
	\end{minipage}\par\medskip%
}
\newcounter{algostep}

\newcommand{\norm}[1]{\left\lVert#1\right\rVert}

\newcommand{\Xobs}{\mathcal{X}\big|_{\mathcal{O}}}
\newcommand{\Yobs}{\mathcal{Y}\big|_{\mathcal{O}}}
\newcommand{\Ytobs}{\widetilde{\mathcal{Y}}\big|_{\mathcal{O}}}
\theoremstyle{plain}
\newtheorem{theorem}{Theorem}[section]
\newtheorem{proposition}[theorem]{Proposition}
\newtheorem{lemma}[theorem]{Lemma}
\newtheorem{corollary}[theorem]{Corollary}
\theoremstyle{definition}
\newtheorem{definition}[theorem]{Definition}
\newtheorem{example}[theorem]{Example}
\newtheorem{remark}[theorem]{Remark}
\makeatletter
\newenvironment{wtable}[1][htbp]{\begin{figure}[#1]\def\@captype{table}}{\end{figure}}
\makeatother
\usepackage{hyperref}
\title{Exact Recovery of Sparse-Corrupted Linear Systems over Finite Fields via Mixed-Integer Programming: A Hill Cipher Case Study}
\renewcommand{\shorttitle}{Sparse-Corrupted Linear Systems over Finite Fields}
\author{\href{https://orcid.org/0000-0002-7578-2516}{\includegraphics[scale=0.06]{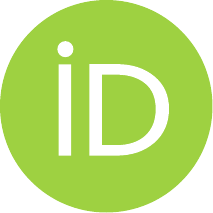}\hspace{1mm}Deniz Akkaya}\\
	Department of Industrial Engineering\\
	Ya\c{s}ar University, \.{I}zmir 35100, Turkey\\
	\texttt{deniz.akkaya@yasar.edu.tr}}
\date{}
\hypersetup{
colorlinks=true, linkcolor=blue, citecolor=blue, urlcolor=blue,
pdftitle={Exact Recovery of Sparse-Corrupted Linear Systems over Finite Fields via Mixed-Integer Programming: A Hill Cipher Case Study},
pdfauthor={Deniz Akkaya},
pdfkeywords={Mixed-integer linear programming, Finite fields, Sparse error correction, Discrete block metric, Exact recovery, Hill cipher},
}
\begin{document}
\maketitle
\begin{abstract}
We study the recovery of an unknown invertible matrix over a prime finite field from linear observations with sparse corruption, equivalent to decoding an interleaved linear code under burst errors. Using the Hill cipher as a transparent benchmark, we formulate recovery as a mixed-integer linear program that minimizes the discrete block metric of the residual subject to invertibility. Enforcing invertibility through the permutation expansion of the determinant makes this formulation grow super-exponentially in the block size, whereas an inverse-matrix certificate needs polynomially many variables. Two recovery algorithms solve a smaller relaxation and remove singular candidates by an exact, finite exclusion rule.
		
		Under a known-plaintext model, the relaxation recovers the key whenever the observed plaintext matrix has full row rank, and the key is the unique minimizer of the discrete loss within the unique-decoding radius of the code spanned by the plaintext. For random plaintext and errors, an explicit bound shows that the key remains identifiable far beyond this radius, with over 99\% of blocks corrupted when many are observed. On a 29-symbol alphabet the noiseless algorithm recovers the key in every trial, and the corrupted-observation algorithm in over 99\% of trials at block size two within two minutes. Exhaustive decoding over block subsets, which carries the same guarantee, returns the key in every trial at block sizes two to four, two to five orders of magnitude faster, while the mixed-integer approach recovers the key in at most 30\% of trials at block size four within five minutes.
\end{abstract}


	\section{Introduction}
	Recovering an unknown invertible matrix from linear observations that are subject to sparse corruption is a fundamental problem in finite-field robust estimation. In the real-valued setting this problem is well studied: compressed sensing and robust regression theory show that an $\ell_0$-penalized program recovers the true parameter whenever a Restricted Isometry Property (RIP) holds and the corruption is sufficiently sparse~\cite{candes1,donoho1}. The analogous problem over a \emph{finite field} $\mathbb{Z}_w$ is more algebraically constrained: the unknown matrix must be \emph{invertible} over the field, the residual is measured by the discrete block metric, which counts nonzero columns, rather than by a continuous norm, and the optimization domain is discrete.
	
	Over a finite field this recovery problem is a decoding problem. The rows of $\hat{A}\Xobs$ are codewords of the linear code spanned by the rows of $\Xobs$, so the observed ciphertext is an $n$-fold interleaved codeword, and a corrupted block is an error in the same coordinate of all $n$ interleaved words, a burst error. Unique decoding of every error pattern of weight less than half the minimum distance, and the fact that every $n$ columns of $\Xobs$ are linearly independent exactly when this code is maximum distance separable, are classical~\cite{macwilliams1}, and interleaved codes can be decoded beyond that radius when the error vectors are linearly independent~\cite{metzner1}. The Hill cipher~\cite{hill1,hill2} provides an ideal benchmark for developing and validating such methods. It is a linear block cipher over $\mathbb{Z}_w$: the ciphertext is simply $Y = AX \pmod{w}$ for an unknown invertible key matrix $A$ and plaintext $X$. Because the algebraic structure is fully explicit and the cipher is well understood, it offers a controlled testbed: correctness of the optimization model can be verified analytically, and the problem is non-trivial as soon as observations are corrupted. The cipher's cryptographic simplicity is therefore a feature, not a limitation; it keeps the benchmark transparent while the MILP methodology generalizes to any linear system over a finite field.
	
	Decryption strategies for various alphabet sizes are discussed in \cite{hill1,hill2,eisenberg1,overbey1}; none use integer programming. The classical Hill cipher's vulnerability to known-plaintext attack via direct linear algebra is well known, and a separate line of work has studied both statistical, ciphertext-only attacks on it (goodness-of-fit scoring over candidate key rows~\cite{yum1}, and a divide-and-conquer attack that recovers $d\times d$ keys over $\mathbb{Z}_{26}$ from English ciphertext in time $O(d\,13^d)$~\cite{khazaei1}) and proposed structural fixes intended to remove the known-plaintext weakness altogether~\cite{toorani1}; the latter was itself subsequently broken by a chosen-plaintext attack~\cite{keliher1}. None of this line of work uses integer programming or addresses the corrupted-observation setting studied here. The use of MILP in symmetric-key cryptanalysis has grown rapidly, primarily for searching differential and linear characteristics in block ciphers~\cite{mouha1,sun1}, but also for recovering the internal state of stream ciphers~\cite{borghoff1}; integer and linear programming are also established tools for decoding linear codes~\cite{helmling1}.
	
	The present paper applies MILP to this decoding problem, the \emph{direct key-recovery} problem under sparse observation noise, and compares it with exhaustive decoding over subsets of $n$ observed blocks. The core modeling challenges are linearizing the non-linear invertibility constraint (handled via McCormick envelopes of the permutation expansion of $\det(A)$) and reformulating the column-$\ell_0$ objective as a mixed-integer program. We also count the size of this formulation as a function of the block size~$n$, and give an inverse-matrix certificate that encodes invertibility exactly with polynomially many variables. Throughout this paper we operate under the \emph{known-plaintext model}: a set $\mathcal{O}$ of plaintext--ciphertext block pairs is observed, and the goal is to recover the key matrix $\hat{A}$. We write $x^k$ and $y^k$ for the plaintext and ciphertext blocks of the $k$-th observed pair, $\Xobs$ and $\Yobs$ for the $n\times|\mathcal{O}|$ matrices with columns $x^k$ and $y^k$, and $\Ytobs$ for the observed, possibly corrupted, ciphertext matrix. The Haar condition used below requires every $n$ of the observed plaintext blocks to be linearly independent (Definition~\ref{def:haar}). In the corrupted setting the observed ciphertext blocks may differ from $\hat{A}x^k$ at up to $\kappa$ positions, but the corresponding plaintext blocks are assumed exact.
	
	The main contributions of this paper are as follows.
	\begin{itemize}
		\item Corrupted Recovery Algorithm (CRA), which solves (P$_0$) and removes singular candidates by an exact null-space exclusion rule with a proven finite-termination bound. Within the unique-decoding radius of the code spanned by the rows of $\Xobs$, which the Haar condition and the sparsity bound $\kappa\leq\lfloor(|\mathcal{O}|-n)/2\rfloor$ guarantee, $\hat{A}$ is the unique minimizer among all matrices, so the first solve of (P$_0$) already returns it and the exclusion rule is needed only outside that radius (Section~\ref{sec:noise}).
		\item An invertible competitor at the unique-decoding radius for every block size $n\geq2$ and every plaintext matrix (Proposition~\ref{prop:tight-all}), a certificate that a decoded key is the unique minimizer which needs no knowledge of $\kappa$ (Proposition~\ref{prop:certificate}), and the observation that wrong plaintext blocks are corrupted blocks of the same kind because the key is invertible (Remark~\ref{rem:plainerr}); the uniqueness theorem itself is the classical unique-decoding bound (Section~\ref{sec:noise}).
		\item A bound on the probability that a matrix other than $\hat{A}$ fits the corrupted observations as well as $\hat{A}$ when the plaintext and the errors are random (Proposition~\ref{prop:random}), and a threshold on the corrupted share below which this probability tends to zero as more blocks are observed (Corollary~\ref{cor:threshold}): for $n=2$ and $w=29$ the threshold is $\theta^*(2,29)\approx0.9966$, against a share tending to $(1-1/w)/2\approx0.483$ for the deterministic radius; outside the event that the bound controls, exhaustive subset decoding returns $\hat{A}$ (Section~\ref{sec:noise}).
		\item Noiseless Recovery Algorithm (NRA) with finite termination and exact-recovery guarantees (Section~\ref{sec:noiseless}).
		\item Proof that a relaxation~(P$_0$) of~(P) recovers the exact key under conditions that hold with quantified probability (Section~\ref{sec:noiseless}).
		\item A complete MILP~(P) for the key-recovery problem over a prime finite field, with explicit variable bounds ensuring finite MILP solvability, whose determinant block grows like $n!\,(q^*+2)^n$, and an inverse-matrix certificate that replaces this block by one of polynomial size (Section~\ref{sec:milp}); neither NRA nor CRA solves (P).
		\item An exact closed-form Haar condition probability for $n=2$, tighter than the union bound, with a remark clarifying that Haar is sufficient but not necessary for CRA to succeed (Section~\ref{sec:noise}).
		\item A computational comparison of CRA with exhaustive subset decoding, which carries the same guarantee, at $n=2,3,4$ (Section~\ref{sec:baseline}): enumeration returns $\hat{A}$ in every trial, two of them ties that it breaks by its order of subsets, and is faster at every size tested, and the linear relaxation of (P$_0$) has optimal value zero whenever no plaintext block is zero or has all its entries equal to $w-1$ (Section~\ref{sec:cra_k2}), which locates the open computational question in the strength of the formulation.
	\end{itemize}
	The remainder of the paper is organized as follows. Section~\ref{sec:prelim} fixes notation, states the finite-field preliminaries the rest of the paper relies on, and works through a motivating example; Section~\ref{sec:milp} builds the exact MILP~(P) and counts its size; Section~\ref{sec:noiseless} develops the noiseless theory and the NRA; Section~\ref{sec:noise} extends this to the corrupted setting and the CRA; Section~\ref{sec:results} reports computational results; and Section~\ref{sec:conclusion} concludes.
	\section{Preliminaries and a Motivating Example}\label{sec:prelim}
	We consider the uppercase English alphabet augmented with three additional symbols: space ($\sqcup$), question mark (?), and period (.), giving 29 distinct symbols identified with $\mathbb{Z}_{29}$. Table~\ref{tab:alphabet} gives the complete encoding.
	\begin{table}[htbp]
		\centering
		\caption{Symbol-to-integer encoding for $\mathbb{Z}_{29}$.}
		\label{tab:alphabet}
		\small
		\begin{tabular}{c|c||c|c||c|c||c|c}
			\toprule
			Symbol & Code & Symbol & Code & Symbol & Code & Symbol & Code \\
			\midrule
			A & 0  & H & 7  & O & 14 & V & 21 \\
			B & 1  & I & 8  & P & 15 & W & 22 \\
			C & 2  & J & 9  & Q & 16 & X & 23 \\
			D & 3  & K & 10 & R & 17 & Y & 24 \\
			E & 4  & L & 11 & S & 18 & Z & 25 \\
			F & 5  & M & 12 & T & 19 & . & 26 \\
			G & 6  & N & 13 & U & 20 & ? & 27 \\
			\multicolumn{6}{c||}{}  & $\sqcup$ & 28 \\
			\bottomrule
		\end{tabular}
	\end{table}
	
	\begin{example}\label{ex:motivating}
		We use ``GOOD MORNING'' as a running example. Partitioning into blocks of length $n=2$ gives the six plaintext blocks
		\[
		\begin{bmatrix}6\\14\end{bmatrix},\quad \begin{bmatrix}14\\3\end{bmatrix},\quad \begin{bmatrix}28\\12\end{bmatrix},\quad \begin{bmatrix}14\\17\end{bmatrix},\quad \begin{bmatrix}13\\8\end{bmatrix},\quad \begin{bmatrix}13\\6\end{bmatrix}.
		\]
		The encryption key matrix is
		$\hat{A} = \begin{bmatrix}3 & 4\\3 & 11\end{bmatrix} \in \mathbb{Z}_{29}^{2\times 2}$. Multiplying each block modulo 29 yields ciphertext ``Q?ZRQNX.NLFS''. Suppose the first four pairs are observed:
		\[
		\Xobs =
		\begin{bmatrix}6&14&28&14\\14&3&12&17\end{bmatrix},\qquad
		\Yobs =
		\begin{bmatrix}16&25&16&23\\27&17&13&26\end{bmatrix}.
		\]
		If the third ciphertext block is corrupted (the string becomes ``Q?ZROMX.NLFS''), the corruption matrix satisfies
		$\|\mathcal{C}\|_\delta = 1$ (Definition~\ref{def:delta} below), and we seek to recover $\hat{A}$ by minimizing $\|\Ytobs - A\Xobs\|_\delta$ over invertible $A$.
	\end{example}
	We now fix the algebraic and problem-level preliminaries this example already anticipates. Let $w$ be prime so that $\mathbb{Z}_w$ is a field. The \emph{encryption operator} $F(x)=Ax\pmod{w}$ uses an invertible \emph{key matrix} $A\in\mathbb{Z}_w^{n\times n}$. Throughout, the number $|\mathcal{O}|$ of observed blocks is at least the block size $n$.
	\begin{lemma}\label{lem:inv}
		$A\in\mathbb{Z}_w^{n\times n}$ is invertible over $\mathbb{Z}_w$ if and only if
		$\det(A)\not\equiv 0\pmod{w}$.
	\end{lemma}
	\begin{proof}
		Since $w$ is prime, $\mathbb{Z}_w$ is a field and every nonzero element has a
		multiplicative inverse. The adjugate identity $A\operatorname{adj}(A)=\det(A)I$ implies $A$ is invertible modulo $w$ iff $\det(A)\neq 0$ in $\mathbb{Z}_w$.
	\end{proof}
	With invertibility characterized algebraically, we turn to measuring how far a candidate matrix's output can deviate from the observed ciphertext blocks. The following discrete block metric is the finite-field analogue of the sparse-error norm that the Hill Cipher Problem~\eqref{eq:hcp}, defined at the end of this section, will minimize.
	\begin{definition}\label{def:delta}
		For $A\in\mathbb{Z}_w^{n\times m}$ with columns $a^1,\dots,a^m$, define
		\[
		\|A\|_\delta \;=\; \#\bigl\{s \in [m] : a^s \neq \mathbf{0}\bigr\},
		\]
		the number of nonzero columns of $A$. For $A,B\in\mathbb{Z}_w^{n\times m}$, write $\|A-B\|_\delta$ for the number of column positions at which $A$ and $B$ differ.
	\end{definition}
	This metric will serve two roles later in the paper: as the objective \eqref{P} minimizes (Section~\ref{sec:milp}) and as the tool for proving CRA's output is unique (Section~\ref{sec:noise}). The property we need from it now is a discrete analogue of the triangle inequality:
	\begin{lemma}\label{lem:subadditive}
		For any $A,B\in\mathbb{Z}_w^{n\times m}$,
		$\|A+B\|_\delta \leq \|A\|_\delta + \|B\|_\delta$.
	\end{lemma}
	\begin{proof}
		Column $s$ of $A+B$ is nonzero only if column $s$ of $A$ or column $s$ of $B$ (or both) is nonzero. Hence the support of $A+B$ is contained in the union of the supports of $A$ and $B$, giving $\|A+B\|_\delta \leq \|A\|_\delta + \|B\|_\delta$.
	\end{proof}
	Lemma~\ref{lem:inv} relies on $w$'s primality in a field-specific way; the block metric just introduced does not. The following remark separates these two roles explicitly.
	\begin{remark}\label{rem:field_vs_ring}
		Primality of $w$ is used in two structurally different ways, worth separating up front rather than leaving implicit until the composite-alphabet question resurfaces as future work (Section~\ref{sec:conclusion}). First, \emph{invertibility itself is field-dependent}: Lemma~\ref{lem:inv}'s determinant characterization, the Moore--Penrose pseudo-inverse existence and uniqueness used in Section~\ref{sec:noiseless}, and every probability computation in Sections~\ref{sec:noiseless}--\ref{sec:noise} all rely on $\mathbb{Z}_w$ being a field, since ``nonzero'' and ``invertible'' coincide for scalars only when every nonzero element has a multiplicative inverse, which is false in $\mathbb{Z}_w$ once $w$ is composite (e.g.\ $2\cdot3\equiv0$ in $\mathbb{Z}_6$, yet neither factor is zero). Second, and by contrast, the discrete block metric (Definition~\ref{def:delta}), its sub-additivity, and the MILP construction's bit-decomposition and $\varepsilon$-indicator machinery (Section~\ref{sec:milp}) use only the \emph{additive} group structure of $\mathbb{Z}_w$ and make no appeal to multiplicative inverses; these parts of the paper are unaffected by $w$'s primality and would carry over verbatim to composite $w$. What breaks under composite $w$ is the invertibility side: over the ring $\mathbb{Z}_w$ a matrix is invertible exactly when $\det(A)$ is a unit, that is, when $\gcd(\det(A),w)=1$, so a matrix with $\det(A)\not\equiv0\pmod w$ can still be singular (for instance with $\det(A)=2$ in $\mathbb{Z}_6$). Lemma~\ref{lem:inv}'s equivalence, the linear encoding~\eqref{eq:inv} of invertibility and CRA's invertibility check must therefore be replaced by this unit condition before (P) or CRA could be applied at composite $w$.
	\end{remark}
	The block metric's role is not ad hoc: it mirrors a well-studied real-valued theory, made explicit in the following remark.
	\begin{remark}\label{rem:sparse}
		The discrete block metric $\|\cdot\|_\delta$ is the finite-field analogue of the $\ell_0$ pseudo-norm used in compressed sensing and robust regression~\cite{candes1,donoho1}: it counts support columns rather than measuring entry magnitudes. Sub-additivity (Lemma~\ref{lem:subadditive}) mirrors the sub-additivity of $\ell_0$, and the Hill Cipher Problem~\eqref{eq:hcp} defined below may be viewed as a \emph{robust regression problem over a finite field} with a column-$\ell_0$ loss. The uniqueness argument for CRA (Section~\ref{sec:noise}) is the unique-decoding argument for the code spanned by the rows of $\Xobs$ (Remark~\ref{rem:coding}): the Haar condition makes this code maximum distance separable, with minimum distance $d=|\mathcal{O}|-n+1$, and the sparsity bound $\kappa\leq\lfloor(|\mathcal{O}|-n)/2\rfloor$ is its unique-decoding radius $\lfloor(d-1)/2\rfloor$~\cite{macwilliams1}. The Haar condition itself (Section~\ref{sec:noise}) is the finite-field analogue of requiring every $n$ columns to be in \emph{general position}, the same combinatorial requirement underlying the \emph{spark} condition for unique sparse representations over $\mathbb{R}^n$~\cite{donoho2}.
	\end{remark}
	In the simplest, uncorrupted case, recovering the key is just linear algebra. The next remark records exactly when this direct approach already works, before the general machinery is developed.
	\begin{remark}\label{rem:recover}
		If $\Xobs\Xobs^\top$ is invertible over $\mathbb{Z}_w$, the key is recovered as $\hat{A} = \Yobs\Xobs^\top(\Xobs\Xobs^\top)^{-1}$. This formula fails when the Gram matrix $\Xobs\Xobs^\top$ is singular, and fails entirely in the corrupted setting even if only one block is altered.
	\end{remark}
	Given the observed pairs $\mathcal{O}$, with observed ciphertext $\Ytobs$ (so that $\Ytobs=\Yobs$ in the noiseless case), the \emph{Hill Cipher Problem \eqref{eq:hcp}} is
	\begin{align*}
		\label{eq:hcp}
		\tag{HCP}
		\begin{array}{ll}
			\text{minimize}   & \|\Ytobs - A\,\Xobs\|_{\delta} \\[2pt]
			\text{subject to} & A\in\mathbb{Z}_w^{n\times n},\quad
			\det(A)\not\equiv 0\pmod{w}.
		\end{array}
	\end{align*}
	Example~\ref{ex:motivating} is precisely an instance of \eqref{eq:hcp} with $n=2$, $w=29$, and $\kappa=1$; the rest of the paper develops the machinery to solve it exactly, and to certify when the solution found is provably the unique correct key.
	In Example~\ref{ex:motivating}, corrupting the third ciphertext block gives
	\[
	\mathcal{C}=\begin{bmatrix}0&0&27&0\\0&0&28&0\end{bmatrix},\qquad \Ytobs=\begin{bmatrix}16&25&14&23\\27&17&12&26\end{bmatrix},\qquad \kappa=\|\mathcal{C}\|_\delta=1\leq\Bigl\lfloor\frac{4-2}{2}\Bigr\rfloor=1.
	\]
	On the noiseless blocks the Gram matrix $\Xobs\Xobs^\top$ is invertible over $\mathbb{Z}_{29}$, and NRA (Section~\ref{sec:noiseless}) recovers $\hat{A}$ in $<0.001$\,s. On the corrupted blocks, the four observed plaintext blocks satisfy the Haar condition (Section~\ref{sec:noise}), and CRA solves (P$_0$) with Gurobi, returning $\hat{A}$ in under 2\,s with $\|\Ytobs-\hat{A}\Xobs\|_\delta=1$; this enables correct decryption of the remaining ciphertext blocks ``NLFS''.
	\section{The MILP Formulation}\label{sec:milp}
	We build the exact mixed-integer program in three steps: bit-decompose the key matrix, linearize its determinant so that invertibility becomes a linear constraint, and linearize the discrete block-mismatch objective; the three pieces are then assembled into the complete MILP~\eqref{P}, followed by a variable count of its determinant block. We stress at the outset that \eqref{P} itself (determinant block included) is a formal device used only to count the size of the determinant block; neither NRA (Section~\ref{sec:noiseless}) nor CRA (Section~\ref{sec:noise}) ever solves it, and no experiment in Section~\ref{sec:results} solves it either. Both algorithms instead solve only the invertibility-free relaxation (P$_0$), introduced at the end of this section, at every iteration. The derivation below is carried out in full so that the size of the determinant block can be counted exactly (Table~\ref{tab:vcount}); after the count, an exact encoding of invertibility of polynomial size replaces this block.
	
	Let $q^* = \lfloor\log_2(w-1)\rfloor$; then $q^*+2$ bits suffice to represent any integer in $\{0,\dots,w-1\}$. Introduce binary variables $z_{ijl}\in\{0,1\}$ for $i,j\in[n]$, $l\in\{0,\dots,q^*+1\}$, with
	\begin{equation}\label{eq:aij}
		a_{ij} = \sum_{l=0}^{q^*+1} 2^l\, z_{ijl}, \qquad a_{ij}\leq w-1.
	\end{equation}
	Since $x^k_j$ is known for each observed pair $k$, the product $(Ax^k)_i$ is linear in the $z_{ijl}$:
	\begin{equation}\label{eq:Axk}
		(Ax^k)_i = \sum_{j=1}^{n}\sum_{l=0}^{q^*+1} 2^l\,x^k_j\, z_{ijl}.
	\end{equation}
	With the key matrix bit-decomposed, we turn to its determinant. Write
	\[
	\det(A)=\sum_{\sigma\in S_n}\mathrm{sgn}(\sigma)\prod_{i=1}^n a_{i,\sigma(i)}.
	\]
	Each factor $a_{i,\sigma(i)} = \sum_l 2^l z_{i,\sigma(i),l}$, so each permutation term is a product of $n$ binary sums. For $\sigma\in S_n$ and $\mathcal{L}=(l_1,\dots,l_n)\in\{0,\dots,q^*+1\}^n$, introduce $\upsilon_{\sigma,\mathcal{L}}\in\{0,1\}$ representing the product $\prod_{m=1}^n z_{m,\sigma(m),l_m}$. Since the $z$-variables are binary, the McCormick linearization~\cite{mccormick1} of this $n$-fold binary product is exact:
	\begin{equation}\label{eq:mccormick}
		\upsilon_{\sigma,\mathcal{L}} \leq z_{m,\sigma(m),l_m},\quad
		\upsilon_{\sigma,\mathcal{L}} \geq \sum_{m=1}^n z_{m,\sigma(m),l_m}-(n-1),
		\quad \forall m\in[n],
	\end{equation}
	and the determinant is expressed as
	\begin{equation}\label{eq:det}
		d \;=\; \sum_{\sigma\in S_n}\mathrm{sgn}(\sigma)
		\sum_{\mathcal{L}\in\{0,\dots,q^*+1\}^n}
		\Bigl(\prod_{m=1}^n 2^{l_m}\Bigr)\,\upsilon_{\sigma,\mathcal{L}}.
	\end{equation}
	Note that $d$ is an integer and may be negative; the bound $|d| \leq n!\,(w-1)^n$ holds because every entry of $A$ lies in $\{0,\dots,w-1\}$. The determinant in hand, invertibility becomes a linear condition on $d$. By Lemma~\ref{lem:inv}, $A$ is invertible iff $d \not\equiv 0\pmod{w}$. Equivalently, there exist $\alpha\in\mathbb{Z}$ and $b$ with $1\leq b\leq w-1$ (written $b\in\mathbb{I}_{w-1}$) such that
	\begin{equation}\label{eq:inv}
		d = w\alpha + b.
	\end{equation}
	Write $\bar{d}=n!\,(w-1)^n$ for the bound on $|d|$. Since $1\le b\le w-1$ in $\alpha=(d-b)/w$, the domain $|\alpha|\leq\lceil \bar{d}/w\rceil$ contains every attainable value of $\alpha$ at both extremes of $d$ (the floor $\lfloor \bar{d}/w\rfloor$ can be one unit too tight at the $d=-\bar{d}$ extreme once $b\ge 1$ is accounted for); we use this ceiling form throughout. Either way $\alpha$ has a finite domain that can be encoded with $\lceil\log_2(2\lceil \bar{d}/w\rceil+1)\rceil=O(n\log n+n\log w)$ additional binary variables. It remains to linearize the discrete block-mismatch objective itself. For each observed block $k$ and coordinate $i$, introduce: the modular quotient $\phi^k_i\in\mathbb{Z}_{\geq 0}$, the absolute residual $t^k_i\geq 0$, and the block-mismatch indicator $\tau^k\in\{0,1\}$. The constraints
	\begin{align}
		(Ax^k)_i - y^k_i - w\phi^k_i &\leq  t^k_i, \label{eq:res_ub}\\
		(Ax^k)_i - y^k_i - w\phi^k_i &\geq -t^k_i, \label{eq:res_lb}\\
		\sum_{i=1}^n t^k_i &\geq \tau^k, \label{eq:tau_lb}\\
		\tau^k &\geq \varepsilon\sum_{i=1}^n t^k_i \label{eq:tau_ub}
	\end{align}
	ensure $\tau^k = 1$ iff $Ax^k\not\equiv y^k\pmod{w}$. To see this, note that \eqref{eq:tau_lb}--\eqref{eq:tau_ub} with $\tau^k\in\{0,1\}$ give $\tau^k = 0$ when $\sum_i t^k_i = 0$ and force $\tau^k = 1$ when $\sum_i t^k_i \geq 1$, \emph{provided} $\varepsilon \cdot \sum_i t^k_i \leq 1$ at the maximum possible sum. The maximum of $\sum_i t^k_i$ over $\mathbb{Z}_w^n$ is $n(w-1)$ (each coordinate error at most $w-1$), so any $\varepsilon \leq 1/(n(w-1))$ keeps $\varepsilon\sum_i t^k_i \leq 1$ and maintains feasibility of \eqref{eq:tau_ub}. A concrete choice is $\varepsilon = 1/(n(w-1)+1)$. The bound $(Ax^k)_i \leq n(w-1)^2$ gives the finite range $\phi^k_i \in \{0,\dots,\lfloor n(w-1)^2/w\rfloor\}$. Collecting the pieces above, the exact MILP formulation of \eqref{eq:hcp} is
	\begin{equation}\label{P}\tag{P}
		\begin{array}{ll}
			\text{minimize}   & \displaystyle\sum_{k=1}^{|\mathcal{O}|}\tau^k \\[8pt]
			\text{s.t.}  &
			a_{ij} = \displaystyle\sum_{l=0}^{q^*+1} 2^l z_{ijl},\quad
			a_{ij}\leq w-1, \qquad \forall i,j\in[n], \\[9pt]
			&
			(Ax^k)_i = \displaystyle\sum_{j=1}^{n}\sum_{l=0}^{q^*+1} 2^l\,x^k_j\, z_{ijl},
			\qquad \forall k\in[|\mathcal{O}|],\ i\in[n], \\[9pt]
			&
			\upsilon_{\sigma,\mathcal{L}} \leq z_{m,\sigma(m),l_m}, \qquad
			\upsilon_{\sigma,\mathcal{L}} \geq \displaystyle\sum_{m=1}^n z_{m,\sigma(m),l_m}-(n-1), \\
			&
			\hspace{8em}\forall\, \sigma\in S_n,\ \mathcal{L}\in\{0,\dots,q^*+1\}^n,\ m\in[n], \\[9pt]
			&
			d = \displaystyle\sum_{\sigma\in S_n}\mathrm{sgn}(\sigma)
			\sum_{\mathcal{L}\in\{0,\dots,q^*+1\}^n}
			\Bigl(\prod_{m=1}^n 2^{l_m}\Bigr)\,\upsilon_{\sigma,\mathcal{L}}, \\[9pt]
			&
			d = w\alpha + b,\quad b\in\mathbb{I}_{w-1},\quad
			|\alpha|\leq\Bigl\lceil \dfrac{n!\,(w-1)^n}{w}\Bigr\rceil, \\[11pt]
			&
			(Ax^k)_i - y^k_i - w\phi^k_i \leq t^k_i, \qquad
			(Ax^k)_i - y^k_i - w\phi^k_i \geq -t^k_i, \\
			&
			\hspace{8em}\forall k\in[|\mathcal{O}|],\ i\in[n], \\[9pt]
			&
			\displaystyle\sum_{i=1}^n t^k_i \geq \tau^k, \qquad
			\tau^k \geq \varepsilon\sum_{i=1}^n t^k_i, \qquad \forall k\in[|\mathcal{O}|], \\[9pt]
			&
			\phi^k_i\in\Bigl\{0,\dots,\Bigl\lfloor \dfrac{n(w-1)^2}{w}\Bigr\rfloor\Bigr\}, \quad
			t^k_i\geq 0, \qquad \forall k\in[|\mathcal{O}|],\ i\in[n], \\[9pt]
			&
			z_{ijl},\ \upsilon_{\sigma,\mathcal{L}},\ \tau^k\in\{0,1\}.
		\end{array}
	\end{equation}
	The \emph{relaxed MILP} (P$_0$) is obtained by omitting the invertibility constraint $d=w\alpha+b$, $b\in\mathbb{I}_{w-1}$ from (P), along with the determinant-defining equation and the $\upsilon_{\sigma,\mathcal{L}}$ auxiliaries themselves, since nothing else in (P$_0$) references them. It is a proper MILP, carries none of the $n!\,(q^*+2)^n$ cost of the determinant block, and is what both NRA and CRA solve at every iteration of their candidate-removal loops (Sections~\ref{sec:noiseless} and~\ref{sec:noise}).
	
	We close this section with the variable count that determines how far (P) can actually be solved. The binary variables in (P) fall into three groups: $n^2(q^*+2)$ for the key matrix, $n!\,(q^*+2)^n$ for the determinant linearization (McCormick auxiliaries), and $|\mathcal{O}|$ block-mismatch indicators~$\tau^k$. The continuous and integer variables ($t^k_i$, $\phi^k_i$, $\alpha$, $b$) are all bounded and add $2n|\mathcal{O}|+2$ further variables. Table~\ref{tab:vcount} reports the binary-variable count for $w=29$ ($q^*=4$, $q^*+2=6$) and $|\mathcal{O}|=5$ as $n$ grows.
	\begin{table}[htbp]
		\centering
		\caption{Binary-variable count in (P) for $w=29$, $|\mathcal{O}|=5$.
			The column ``Det.\ bits'' is $n!\,(q^*+2)^n$.}
		\label{tab:vcount}
		\small
		\begin{tabular}{crrrr}
			\toprule
			$n$ & Key bits & Det.\ bits & $|\mathcal{O}|$ & Total binary \\
			\midrule
			2 & 24    & 72          & 5 & 101          \\
			3 & 54    & 1\,296      & 5 & 1\,355       \\
			4 & 96    & 31\,104     & 5 & 31\,205      \\
			5 & 150   & 933\,120    & 5 & 933\,275     \\
			\bottomrule
		\end{tabular}
	\end{table}
	The $n!\,(q^*+2)^n$ term grows super-exponentially because of the factorial, and it is a property of the permutation expansion~\eqref{eq:det}, not of invertibility. Invertibility has an exact certificate of polynomial size: $A$ is invertible over $\mathbb{Z}_w$ if and only if there are $B\in\{0,\dots,w-1\}^{n\times n}$ and $\Psi\in\mathbb{Z}^{n\times n}$ with $0\leq\Psi_{ij}\leq\lfloor n(w-1)^2/w\rfloor$ such that
	\begin{equation}\label{eq:invcert}
		AB=I+w\Psi .
	\end{equation}
	Each product $z_{ikl}b_{kj}$ of a key bit and an entry of $B$ is linearized exactly by $u_{iklj}\leq(w-1)z_{ikl}$, $u_{iklj}\leq b_{kj}$, $u_{iklj}\geq b_{kj}-(w-1)(1-z_{ikl})$ and $u_{iklj}\geq0$, with $(AB)_{ij}=\sum_{k=1}^{n}\sum_{l=0}^{q^*+1}2^l u_{iklj}$. This uses $n^3(q^*+2)$ product variables, $2n^2$ integer variables and $4n^3(q^*+2)+n^2$ constraints in place of the determinant block: for $w=29$, $180$ variables instead of $1\,296$ binaries at $n=3$, and $416$ instead of $31\,104$ at $n=4$.
	
	This growth applies to \emph{(P) as displayed}, not to the algorithms actually used to solve the recovery problem. Neither NRA (Section~\ref{sec:noiseless}) nor CRA (Section~\ref{sec:noise}) ever needs to solve (P) with the determinant block included: both instead solve the much smaller (P$_0$), that is, (P) with the entire determinant linearization and the invertibility constraint omitted, leaving only the key-bit and block-mismatch variables, and enforce invertibility \emph{outside} the solve, by checking the returned candidate with ordinary linear algebra ($\det(A)\bmod w$, $O(n^3)$) and, if it is singular, excluding it before re-solving (P$_0$) again. Section~\ref{sec:noiseless} shows that this exclusion can be made exact and cheap: it rules out an entire family of singular matrices per iteration rather than one at a time, so the loop needs at most $(w^n-1)/(w-1)$ iterations, a bound that grows like $w^{n-1}$ but does not depend on $|\mathcal{O}|$, and (P$_0$) itself carries none of the $n!\,(q^*+2)^n$ cost above at any iteration. The practical cost of NRA and CRA is therefore not governed by the size of the determinant block of (P); Section~\ref{sec:results} reports where the removal-loop algorithms stop scaling in practice.
	
	Separately from that algorithmic point, (P) itself, if one wants to solve the fully invertibility-constrained problem directly (e.g.\ to certify optimality in one shot rather than iteratively), can also be made cheaper. Potential remedies for larger $n$ include branch-and-price decomposition~\cite{barnhart1} (with one pricing subproblem per permutation $\sigma\in S_n$), Benders decomposition~\cite{benders1} separating the invertibility cut from the residual MILP, or replacing the determinant by the exact inverse-matrix certificate~\eqref{eq:invcert} given above, which is of polynomial size. One such remedy can in fact be carried out exactly: linearizing each permutation's product \emph{sequentially}, one factor at a time, instead of as a single $n$-way McCormick product, removes the exponential-in-$n$ factor from the per-permutation cost entirely, leaving the $n!$ enumeration of $S_n$ as the sole remaining source of super-exponential growth; the branch-and-price and Benders remedies above remain the natural candidates for that residual factorial, and are left for future work.
	
	\begin{proposition}\label{prop:reduced-det}
		Let $\beta=q^*+1$. Since $q^*=\lfloor\log_2(w-1)\rfloor$ gives $w-1<2^{q^*+1}$, $\beta$ bits already suffice to represent any integer in $\{0,\dots,w-1\}$, one fewer than the $q^*+2$ used in \eqref{eq:aij}. For each permutation $\sigma\in S_n$, linearize $\prod_{i=1}^n a_{i,\sigma(i)}$ by the chain
		\[
		p_1=a_{1,\sigma(1)}, \qquad p_k=p_{k-1}\cdot a_{k,\sigma(k)}\ \ (k=2,\dots,n),
		\]
		where each product $p_k$ is formed, bit by bit, from the $\beta$-bit expansion of $a_{k,\sigma(k)}$ and a $(k-1)\beta$-bit expansion of $p_{k-1}$ via ordinary binary-multiplication McCormick, and, for $k<n$, $p_k$ is itself re-expanded into $k\beta$ fresh bits so the chain can continue. This construction is exact and uses exactly
		\[
		V(n) \;=\; \binom{n}{2}\,\beta(\beta+1) \;-\; \beta
		\]
		auxiliary binary variables per permutation, hence $n!\,V(n)$ binary variables in total across $S_n$. For fixed $w$, $V(n)$ is polynomial in $n$ (of order $n^2\beta^2/2$), so the factorial $n!$ is the only super-exponential factor left. This replaces the $n!\,(q^*+2)^n$ of \eqref{eq:det}.
	\end{proposition}
	\begin{proof}
		We begin by showing that the chain construction is exact. For binary $x,y\in\{0,1\}$, the McCormick inequalities
		$v\leq x$, $v\leq y$, $v\geq x+y-1$ together with $v\in\{0,1\}$ force
		$v=xy$; this is exactly the identity already used for
		\eqref{eq:mccormick}, applied here to a single pair of bits at a time.
		We show by induction on $k$ that $p_k$ (as constructed) equals the true
		partial product $\prod_{i=1}^k a_{i,\sigma(i)}$ and satisfies
		$p_k<2^{k\beta}$.
		For $k=1$, $p_1=a_{1,\sigma(1)}\in\{0,\dots,w-1\}$ and $w-1<2^\beta$, so
		the base case holds by definition of $\beta$.
		Assume $p_{k-1}=\sum_{i=0}^{(k-1)\beta-1}2^i\hat z_{k-1,i}$ exactly, with
		$p_{k-1}<2^{(k-1)\beta}$. Writing $a_{k,\sigma(k)}=\sum_{j=0}^{\beta-1}2^j
		z_{k,\sigma(k),j}$ and introducing $v_{ij}=\hat z_{k-1,i}\,z_{k,\sigma(k),j}$
		for every bit pair $(i,j)$ via the McCormick identity above, the
		distributive law gives
		\[
		\begin{aligned}
		p_{k-1}\cdot a_{k,\sigma(k)}
		&= \Bigl(\sum_i 2^i\hat z_{k-1,i}\Bigr)\Bigl(\sum_j 2^j z_{k,\sigma(k),j}\Bigr)\\
		&= \sum_{i,j}2^{i+j}\hat z_{k-1,i}z_{k,\sigma(k),j}
		= \sum_{i,j}2^{i+j}v_{ij} \;=:\; p_k,
		\end{aligned}
		\]
		so $p_k$ is exactly the claimed product. Since
		$p_k=p_{k-1}\cdot a_{k,\sigma(k)}\leq(w-1)^{k-1}(w-1)=(w-1)^k<2^{k\beta}$,
		$p_k$ admits a (unique) exact binary expansion in $k\beta$ bits, which we
		introduce as fresh variables $\hat z_{k,l}$ whenever $k<n$, completing the
		induction; for $k=n$ no further expansion is needed; $p_n$ is used
		directly as $\prod_{i=1}^n a_{i,\sigma(i)}$ in place of
		$\sum_{\mathcal{L}}\bigl(\prod_m 2^{l_m}\bigr)\upsilon_{\sigma,\mathcal{L}}$
		in \eqref{eq:det}.
		
		With exactness established, we count the auxiliary variables. Step $k$ ($2\leq k\leq n$) introduces $(k-1)\beta\cdot\beta$
		pairwise McCormick variables $v_{ij}$ (bit-lengths $(k-1)\beta$ and
		$\beta$ of $p_{k-1}$ and $a_{k,\sigma(k)}$ respectively), and, if $k<n$,
		a further $k\beta$ fresh decomposition variables $\hat z_{k,l}$. Summing
		over $k=2,\dots,n$ and using $\sum_{k=2}^n(k-1)=\binom n2$:
		\[
		\underbrace{\beta^2\sum_{k=2}^n(k-1)}_{\text{pairwise}}
		\;+\;
		\underbrace{\beta\sum_{k=2}^{n-1}k}_{\text{decomposition}}
		\;=\;
		\beta^2\binom n2 + \beta\Bigl(\binom n2-1\Bigr)
		\;=\;
		\binom n2\beta(\beta+1)-\beta \;=\; V(n),
		\]
		giving $n!\,V(n)$ in total across all permutations.
	\end{proof}
	Table~\ref{tab:vcount-reduced} recomputes Table~\ref{tab:vcount}'s
	binary-variable counts under Proposition~\ref{prop:reduced-det} (which
	also uses the tightened $\beta=q^*+1$ for the key-matrix bits
	themselves, in place of $q^*+2$). For $w=29$ ($\beta=5$) the reduction
	is already a factor of $1.4\times$ at $n=2$ (from the tighter bit-width
	alone) and grows to two orders of magnitude by $n=6$; this raises the
	ceiling of the \emph{direct}, fully invertibility-constrained (P), were
	one to solve it in a single pass as discussed above, from
	$n=3$ to at least $n=4$, and plausibly $n=5$, though the $n!$ term
	still makes $n\geq 6$ hard.
	
	\begin{table}[htbp]
		\centering
		\caption{Binary-variable count under Proposition~\ref{prop:reduced-det}
			for $w=29$, $|\mathcal{O}|=5$, against the original $n!\,(q^*+2)^n$
			construction of \eqref{eq:det} (as tabulated in Table~\ref{tab:vcount}
			for $n\leq 5$, and by the same formula for $n=6$, beyond that table's
			range). ``Det.\ bits'' is $n!\,V(n)$.}
		\label{tab:vcount-reduced}
		\small
		\begin{tabular}{crrrrr}
			\toprule
			$n$ & Key bits & Det.\ bits & Total binary & Original total & Speed-up \\
			\midrule
			2 & 20  & 50      & 75      & 101         & $1.4\times$ \\
			3 & 45  & 510     & 560     & 1\,355      & $2.4\times$ \\
			4 & 80  & 4\,200  & 4\,285  & 31\,205     & $7.3\times$ \\
			5 & 125 & 35\,400 & 35\,530 & 933\,275    & $26.3\times$ \\
			6 & 180 & 320\,400& 320\,585& 33\,592\,541& $104.8\times$ \\
			\bottomrule
		\end{tabular}
	\end{table}
	\section{Noiseless Recovery}\label{sec:noiseless}
	Throughout this section assume the \emph{noiseless} setting:
	$\Yobs\equiv\hat{A}\Xobs\pmod{w}$ for an unknown invertible $\hat{A}$.
	Four programs are used; their logical relationships are
	\[
	(\mathrm{P}_0)\;\supset\;(\mathrm{P})\qquad\text{and}\qquad(\mathrm{RFP})\;\supset\;(\mathrm{FP}),
	\]
	where in each pair the program on the left of $\supset$ is a relaxation of the one on the right (fewer constraints).
	Since $\hat{A}$ achieves objective zero in (HCP) and the objective is
	non-negative, (HCP) is equivalent in the noiseless case to finding any
	invertible solution of the linear system, the \emph{Feasibility Problem (FP)}:
	\begin{equation}\tag{FP}
		\text{find } A\in\mathbb{Z}_w^{n\times n}
		\quad\text{s.t.}\quad
		A\Xobs\equiv\Yobs\pmod{w},\quad\det(A)\not\equiv 0\pmod{w}.
	\end{equation}
	More precisely, the feasible optimal sets of (HCP) and (FP) coincide in the
	noiseless case; any solver for (P) with objective forced to zero solves (FP).
	Dropping invertibility from (FP) gives the \emph{Relaxed FP (RFP)}:
	\begin{equation}\tag{RFP}
		\text{find } A\in\mathbb{Z}_w^{n\times n}
		\quad\text{s.t.}\quad
		A\Xobs\equiv\Yobs\pmod{w}.
	\end{equation}
	Equivalently, (RFP) is (P$_0$) with the objective forced to zero.
	Theorem~\ref{thm:solsequiv} below gives conditions under which every solution
	of (RFP) is already invertible, collapsing (FP) and (RFP).
	\begin{lemma}\label{lem:pseudoinv}
		Let $X\in\mathbb{Z}_w^{n\times m}$ with $w$ prime.
		The Moore--Penrose pseudo-inverse of $X$ exists and is unique if and only if
		$\mathrm{rank}(X)=\mathrm{rank}(X X^\top)=\mathrm{rank}(X^\top X)$.
	\end{lemma}
	\begin{proof}
		This is the standard characterization over any field; see~\cite{pearl1,wu1}.
		Since $\mathbb{Z}_w$ is a field for prime $w$, the characterization applies;
		uniqueness follows from~\cite{dang1}.
	\end{proof}
	The pseudo-inverse existence condition above gives the first
	exact-recovery guarantee: a Gram-invertibility condition on $\Xobs$
	that forces every solution of (RFP) to coincide with the true key.
	\begin{theorem}
		\label{thm:solsequiv}
		Let $\Yobs\equiv\hat{A}\Xobs\pmod{w}$ with $\hat{A}$ invertible.
		Suppose $\gcd(\det(\Xobs\Xobs^\top),w)=1$
		(i.e.\ $\Xobs\Xobs^\top$ is invertible over $\mathbb{Z}_w$).
		Then every solution of (RFP) equals $\hat{A}$.
	\end{theorem}
	\begin{proof}
		Let $A$ solve (RFP), so $A\Xobs\equiv\hat{A}\Xobs$.
		Post-multiplying by $\Xobs^\top$ and taking determinants:
		\[
		\det(A)\cdot\det(\Xobs\Xobs^\top)\equiv
		\det(\hat{A})\cdot\det(\Xobs\Xobs^\top)\pmod{w}.
		\]
		Since $\det(\Xobs\Xobs^\top)$ is invertible mod $w$, cancel it to obtain
		$\det(A)\equiv\det(\hat{A})\not\equiv 0$, so $A$ is invertible.
		The hypothesis also implies $\mathrm{rank}(\Xobs)=n$, so $\Xobs$ has a right
		pseudo-inverse $\Xobs^+=\Xobs^\top(\Xobs\Xobs^\top)^{-1}$ satisfying
		$\Xobs\Xobs^+=I_n$.
		From $(A-\hat{A})\Xobs=0$, multiplying on the right by $\Xobs^+$:
		$(A-\hat{A})I_n=0$, i.e.\ $A=\hat{A}$.
	\end{proof}
	Theorem~\ref{thm:solsequiv}'s Gram-invertibility condition is one sufficient
	condition for exact recovery from (RFP) alone; a second, more elementary
	condition, an invertible sub-matrix sitting directly inside $\Xobs$, also
	suffices on its own, without any reference to the Gram matrix:
	\begin{theorem}\label{thm:solssub}
		If $\Xobs$ contains an invertible $n\times n$ sub-matrix $\mathbb{X}$, with
		$\mathbb{Y}$ the corresponding columns of $\Yobs$, then
		$\hat{A}=\mathbb{Y}\mathbb{X}^{-1}$ is the unique solution of (RFP).
	\end{theorem}
	\begin{proof}
		$\hat{A}\mathbb{X}=\mathbb{Y}$ gives $\hat{A}=\mathbb{Y}\mathbb{X}^{-1}$.
		If $B$ solves (RFP) then $(B-\hat{A})\mathbb{X}=0$; invertibility of $\mathbb{X}$
		gives $B=\hat{A}$.
	\end{proof}
	Theorems~\ref{thm:solsequiv} and~\ref{thm:solssub} give two different
	sufficient conditions for exact recovery from (RFP) alone. Both hold with
	overwhelming probability once enough blocks are observed:
	\begin{theorem}\label{thm:probability}
		Let $\Xobs\sim\mathrm{Unif}(0,w-1)^{n\times|\mathcal{O}|}$.
		The probability that $\Xobs$ has rank $n$ (equivalently, contains an invertible
		$n\times n$ sub-matrix) is
		\[
		p_n(w,|\mathcal{O}|)=\prod_{i=|\mathcal{O}|-n+1}^{|\mathcal{O}|}
		\Bigl(1-\frac{1}{w^i}\Bigr).
		\]
	\end{theorem}
	\begin{proof}
		Row 1 of $\Xobs$ is non-zero with probability $1-w^{-|\mathcal{O}|}$.
		Given $r<n$ linearly independent rows, their span has $w^r$ elements, so the $(r+1)$-th row lies outside it with probability $1-w^{r-|\mathcal{O}|}$.
		Multiplying over $r=0,\dots,n-1$ gives the stated product;
		see also~\cite{cooper1,salmond1}.
	\end{proof}
	\begin{remark}\label{rem:uniform}
		Theorem~\ref{thm:probability} assumes uniformly random plaintext blocks.
		In practice, English plaintext is non-uniform: letter frequencies concentrate
		on a subset of $\mathbb{Z}_{29}$, which may reduce the effective rank of
		$\Xobs$. Nonetheless, for $n=2$, $w=29$, and $|\mathcal{O}|\geq 5$, the
		probability $p_2(29,5)=(1-29^{-4})(1-29^{-5})\approx 1-1.46\times10^{-6}
		\approx 0.999998$ is so close to 1 that the assumption has negligible
		practical effect; our experiments use randomly generated plaintext to match
		the theorem's conditions. Section~\ref{sec:plaintext} tests this claim
		directly against real English text rather than arguing it only from the
		uniform-plaintext probability bound.
	\end{remark}
	These recovery guarantees motivate a simple, correct-by-construction procedure
	for the noiseless case:
	\begin{myalgo}{Noiseless Recovery Algorithm (NRA)}
		\item \textbf{Input:} $w$,\; $\Xobs$,\; $\Yobs$
		\item \textbf{Output:} an invertible solution of (FP), which equals $\hat{A}$ whenever $\mathrm{rank}(\Xobs)=n$ (Theorem~\ref{thm:NRA_sub}).
		\item Set $\mathcal{K}_0\leftarrow\{A\in\mathbb{Z}_w^{n\times n}:
		A\Xobs\equiv\Yobs\pmod{w}\}$.
		\item Solve (P$_0$) to obtain $A_0\in\mathcal{K}_0$; set $t\leftarrow 0$.
		\hfill\textit{(any element of $\mathcal{K}_0$ is optimal in the noiseless case)}
		\item \textbf{While} $\det(A_t)\equiv 0\pmod{w}$:
		\item \quad Find nonzero $v_t\in\mathbb{Z}_w^n$ with
		$A_tv_t\equiv 0\pmod{w}$.
		\hfill\textit{($A_t$ singular $\Rightarrow$ such $v_t$ exists)}
		\item \quad $\mathcal{K}_{t+1}\leftarrow\mathcal{K}_t\setminus
		\{A\in\mathbb{Z}_w^{n\times n}:Av_t\equiv 0\pmod{w}\}$.
		\item \quad Solve (P$_0$) restricted to $\mathcal{K}_{t+1}$ to obtain
		$A_{t+1}$;\; $t\leftarrow t+1$.
		\item \textbf{End while.}
		\item \textbf{Return} $A_t$.
	\end{myalgo}
	When $\mathrm{rank}(\Xobs)=n$, the system $A\Xobs\equiv\Yobs$ has the unique solution $\hat{A}$ (Theorem~\ref{thm:solssub}), which Gaussian elimination over $\mathbb{Z}_w$ finds in $O(n^2|\mathcal{O}|)$ operations, and Algorithm~1 stops after its first solve. The experiments of Section~\ref{sec:results} use this direct computation, through the Gram inversion of Theorem~\ref{thm:NRA_pseudo} or the sub-matrix inversion of Theorem~\ref{thm:NRA_sub}, in place of a call to the MILP solver.
	\begin{proposition}\label{prop:NRA_terminate}
		NRA terminates in at most $(w^n-1)/(w-1)$ iterations.
	\end{proposition}
	\begin{proof}
		We first show that the exclusion step is valid, in the sense that it never removes an invertible matrix. Fix an iteration $t$, with $A_t$ singular and $v_t\neq0$
		as constructed. For any $B$ with $Bv_t\equiv0\pmod w$, $v_t$ is a
		nonzero vector in $\ker(B)$, so $B$ is singular; equivalently, no
		invertible matrix satisfies $Bv_t\equiv0\pmod w$. Hence the removal
		step never discards an invertible candidate; in particular, it
		never discards $\hat{A}$.
		
		We then turn to the iteration bound. Two nonzero vectors $v,v'\in\mathbb{Z}_w^n$
		give the same exclusion set $\{B:Bv\equiv0\}=\{B:Bv'\equiv0\}$ if and
		only if they represent the same point of the projective space
		$\mathbb{P}^{n-1}(\mathbb{Z}_w)$, which has exactly $(w^n-1)/(w-1)$
		points. Since $A_t$ is feasible at iteration $t$ (it was just
		returned by the solve), its direction $v_t$ cannot already have been
		excluded at an earlier iteration, so every iteration excludes a
		projective direction not excluded before. As every singular matrix
		has at least one nonzero null vector and so belongs to at least one
		such family, all singular matrices are excluded from $\mathcal{K}_t$
		after at most $(w^n-1)/(w-1)$ iterations, at which point $A_t$ must
		be invertible. (If $A_t$ has corank $>1$, excluding all of its
		independent null directions at once only strengthens this bound.)
	\end{proof}
	\begin{remark}\label{rem:terminate_practical}
		For $n=2$, $w=29$ this gives at most $(29^2-1)/28=30$ iterations, down from the coarse bound of $w^{n^2}-\prod_{i=0}^{n-1}(w^n-w^i)+1=25\,202$ (the number of singular $2\times2$ matrices over $\mathbb{Z}_{29}$, $25\,201$, plus one) obtained by counting individual singular matrices rather than the $(w^n-1)/(w-1)$ projective directions that classify them.
		In the experiments of Section~\ref{sec:results}, every instance has $\mathrm{rank}(\Xobs)=n$, so the direct computation described after Algorithm~1 applies and the bound above is never approached; it matters for the cases neither theorem covers, and for bounding CRA's loop (Section~\ref{sec:noise}).
	\end{remark}
	The bound just discussed is a worst case over all possible runs. The two
	rank conditions of Theorems~\ref{thm:solsequiv} and~\ref{thm:solssub} do
	better: each guarantees NRA needs only a single iteration, which is exactly
	what the experiments observe in practice.
	\begin{theorem}\label{thm:NRA_pseudo}
		Suppose $\mathrm{rank}(\Xobs)=\mathrm{rank}(\Xobs\Xobs^\top)=n$
		(i.e.\ $\Xobs$ admits a unique pseudo-inverse over $\mathbb{Z}_w$).
		Then NRA returns $\hat{A}$ on the first iteration.
	\end{theorem}
	\begin{proof}
		By Theorem~\ref{thm:solsequiv}, the stated condition makes $\hat{A}$ the
		unique solution of (RFP), i.e.\ $\mathcal{K}_0=\{\hat{A}\}$; NRA's first
		solve of (P$_0$) therefore returns $\hat{A}$ immediately.
	\end{proof}
	The Gram-invertibility condition above needs the pseudo-inverse to exist and
	be unique; the more elementary sub-matrix condition of
	Theorem~\ref{thm:solssub} gives the same single-iteration guarantee by a
	shorter route:
	\begin{theorem}\label{thm:NRA_sub}
		If $\Xobs$ contains an invertible $n\times n$ sub-matrix, NRA returns $\hat{A}$
		on the first iteration.
	\end{theorem}
	\begin{proof}
		By Theorem~\ref{thm:solssub}, every solution of (RFP) equals $\hat{A}$, so
		$\mathcal{K}_0=\{\hat{A}\}$ and NRA returns immediately.
	\end{proof}
	We call an instance \emph{Type~I} if $\Xobs\Xobs^\top$ is invertible, so that Theorem~\ref{thm:NRA_pseudo} applies, and \emph{Type~II} if the Gram matrix is singular but $\Xobs$ still contains an invertible $n\times n$ sub-matrix, so that only Theorem~\ref{thm:NRA_sub} applies. These labels are used in the remainder of the paper.
	\section{Recovery Under Noise}\label{sec:noise}
	Let $\Ytobs=\Yobs+\mathcal{C}\pmod{w}$ where $\mathcal{C}$ is sparse,
	$\|\mathcal{C}\|_\delta=\kappa$.
	Uniqueness of the minimizer is governed by how many plaintext blocks can lie in one hyperplane. Let $s(\Xobs)$ be the largest number of columns of $\Xobs$ that satisfy $h^\top x^k\equiv0\pmod w$ for one nonzero $h\in\mathbb{Z}_w^n$, a zero column counting for every $h$, and let $d_{\min}(\Xobs)=|\mathcal{O}|-s(\Xobs)$.
	\begin{lemma}\label{lem:mindist}
		For every nonzero $D\in\mathbb{Z}_w^{n\times n}$, $\|D\Xobs\|_\delta\geq d_{\min}(\Xobs)$, with equality for $D=uh^\top$ whenever $u\neq0$ and $h$ is normal to a hyperplane that contains $s(\Xobs)$ columns of $\Xobs$. In coding terms, when $\mathrm{rank}(\Xobs)=n$, $d_{\min}(\Xobs)$ is the minimum distance of the code spanned by the rows of $\Xobs$~\cite{macwilliams1}, and the Haar condition holds exactly when $s(\Xobs)=n-1$, that is, when this code is maximum distance separable with $d_{\min}(\Xobs)=|\mathcal{O}|-n+1$.
	\end{lemma}
	\begin{proof}
		A column $x^k$ satisfies $Dx^k\equiv0$ exactly when $x^k\in\ker D$. Since $D\neq0$, $\ker D$ is a proper subspace of $\mathbb{Z}_w^n$ and lies in some hyperplane, so at most $s(\Xobs)$ columns satisfy $Dx^k\equiv0$, and at least $|\mathcal{O}|-s(\Xobs)$ columns of $D\Xobs$ are nonzero. For $D=uh^\top$ we have $Dx^k=(h^\top x^k)\,u$, which vanishes exactly on the columns in the hyperplane $h^\top x\equiv0$. Next, a codeword of the code spanned by the rows of $\Xobs$ is $a^\top\Xobs$ with $a\in\mathbb{Z}_w^n$, and for $a\neq0$ its number of nonzero entries is $|\mathcal{O}|$ minus the number of columns in the hyperplane $\{x\in\mathbb{Z}_w^n:a^\top x\equiv0\}$. When $\mathrm{rank}(\Xobs)=n$, every $a\neq0$ gives a nonzero codeword, so the minimum number of nonzero entries of a nonzero codeword is $|\mathcal{O}|-s(\Xobs)=d_{\min}(\Xobs)$, and the code has length $|\mathcal{O}|$ and dimension $n$. Finally, any $n-1$ columns lie in a common hyperplane, so $s(\Xobs)\geq n-1$, that is, $d_{\min}(\Xobs)\leq|\mathcal{O}|-n+1$, which is the Singleton bound for this code; and $s(\Xobs)\geq n$ holds exactly when some $n$ columns lie in a hyperplane, that is, when some $n\times n$ sub-matrix of $\Xobs$ is singular. Hence the Haar condition holds exactly when $s(\Xobs)=n-1$; it then implies $\mathrm{rank}(\Xobs)=n$, and $d_{\min}(\Xobs)=|\mathcal{O}|-n+1$ attains the Singleton bound.
	\end{proof}
	\begin{myalgo}{Corrupted Recovery Algorithm (CRA)}
		\item \textbf{Input:} $w$,\; $\Xobs$,\; $\Ytobs$
		\item \textbf{Output:} $\hat{A}$
		\item Set $\mathcal{K}_0\leftarrow\mathbb{Z}_w^{n\times n}$.
		\item Solve (P$_0$) to obtain $A_0 = \arg\min_{A\in\mathcal{K}_0}
		\norm{\Ytobs-A\Xobs}_\delta$; set $t\leftarrow 0$.
		\item \textbf{While} $\det(A_t)\equiv 0\pmod{w}$:
		\item \quad Find nonzero $v_t\in\mathbb{Z}_w^n$ with
		$A_tv_t\equiv 0\pmod{w}$.
		\item \quad $\mathcal{K}_{t+1}\leftarrow\mathcal{K}_t\setminus
		\{A\in\mathbb{Z}_w^{n\times n}:Av_t\equiv 0\pmod{w}\}$.
		\item \quad $A_{t+1}\leftarrow\arg\min_{A\in\mathcal{K}_{t+1}}
		\norm{\Ytobs-A\Xobs}_\delta$;\;
		$t\leftarrow t+1$.
		\item \textbf{End while.}
		\item \textbf{Return} $A_t$.
	\end{myalgo}
	The removal
	step is the same exact null-space exclusion validated in
	Proposition~\ref{prop:NRA_terminate}: $v_t$ costs one $O(n^3)$
	null-space computation on the returned $A_t$, and excluding
	$\{B:Bv_t\equiv0\pmod w\}$ is implemented as a single linear constraint
	added to (P$_0$) for the re-solve. No invertible matrix is ever excluded
	by this rule, and by the same counting argument CRA also terminates in
	at most $(w^n-1)/(w-1)$ iterations, $30$ for $n=2$, $w=29$. Under the hypothesis of Theorem~\ref{thm:corruptrecovery} the loop is never entered, since the first solve already returns the invertible matrix $\hat{A}$; the exclusion rule matters only when that hypothesis fails and a minimizer of (P$_0$) is singular. In the experiments that record the number of iterations (Tables~\ref{tab:scaling_n3} and~\ref{tab:scaling_n4}), a second iteration occurred only in three $n=4$ runs that ended at the time limit.
	\begin{remark}\label{rem:kernel_linear}
		The membership test $Bv_t\equiv 0\pmod w$ excluded at each removal step
		admits a direct linear encoding from the key-bit variables $z_{ijl}$
		already present in (P$_0$). For $i\in[n]$, the $i$-th coordinate of
		$Bv_t$ is the linear expression
		$L_i=\sum_{j=1}^n v_{t,j}\sum_{l=0}^{q^*+1}2^l z_{ijl}$.
		Introduce, for each row, a fresh quotient $\varphi_i\in\mathbb{Z}_{\geq0}$
		and residual $r_i\in\{0,\dots,w-1\}$ subject to
		\[
		L_i - w\varphi_i - r_i = 0,\qquad i=1,\dots,n.
		\]
		Since $r_i$ is confined to a single residue class, this forces
		$r_i\equiv L_i\pmod w$ exactly, i.e.\ $r_i$ is the canonical
		non-negative residue of $(Bv_t)_i$. Because every $r_i\geq0$, the sum
		$\sum_i r_i$ vanishes if and only if every $r_i=0$, so the disjunctive
		condition ``not every coordinate of $Bv_t$ is $\equiv0\pmod w$''
		reduces to the single linear cut
		\[
		\sum_{i=1}^n r_i \;\geq\; 1.
		\]
		This is exactly the constraint referenced above: $2n$ new integer
		variables and $n+1$ new constraints per excluded null direction,
		independent of $w$, added to (P$_0$) for the re-solve.
	\end{remark}
	The recovery guarantee itself needs one more ingredient. Just as the noiseless case used an invertible sub-matrix or an invertible Gram matrix, the corrupted case uses a condition on $\Xobs$ strong enough to survive corruption; the simplest is that every $n\times n$ sub-matrix be invertible.
	\begin{definition}\label{def:haar}
		$\Xobs$ satisfies the \emph{Haar condition} over $\mathbb{Z}_w$ if every
		$n\times n$ sub-matrix of $\Xobs$ has full rank over $\mathbb{Z}_w$.
	\end{definition}
	Since the Haar condition is stronger than the existence of a single invertible sub-matrix, we quantify how often it holds for a randomly drawn plaintext matrix. A union bound over all $\binom{|\mathcal{O}|}{n}$ sub-matrices gives a first, though loose, upper bound on the probability that it fails, which we state next.
	\begin{proposition}\label{prop:haar_prob}
		Let $\Xobs\sim\mathrm{Unif}(0,w-1)^{n\times|\mathcal{O}|}$.
		By the union bound over all $\binom{|\mathcal{O}|}{n}$ sub-matrices,
		\[
		P(\text{Haar condition fails})\;\leq\;
		\binom{|\mathcal{O}|}{n}\Bigl(1-\prod_{i=1}^n\bigl(1-w^{-i}\bigr)\Bigr).
		\]
		For $n=2$, $w=29$, $|\mathcal{O}|=5$: the bound is
		$10\times(1-(1-1/29)(1-1/841))\approx 10\times 0.0356 = 0.356$.
	\end{proposition}
	\begin{proof}
		Each fixed $n\times n$ sub-matrix is singular with probability
		$1-\prod_{i=1}^n(1-w^{-i})$
		(the complement of $p_n(w,n)$ from Theorem~\ref{thm:probability}).
		The union bound over $\binom{|\mathcal{O}|}{n}$ sub-matrices gives the result.
	\end{proof}
	\begin{remark}
		The union bound of Proposition~\ref{prop:haar_prob} is weak for large
		$|\mathcal{O}|$: for $n=2$, $w=29$ it does not become vacuous (exceed 1)
		until $|\mathcal{O}|\geq 9$ (see Table~\ref{tab:haar}).
	\end{remark}
	For $n=2$ the slack of the union bound comes entirely from double-counting overlapping sub-matrices. Working directly with projective directions removes it completely and yields an exact closed form; under the sampling model of Proposition~\ref{prop:haar_prob} (formula~\eqref{eq:haar_entrywise} below), the exact failure probability equals the union bound at $|\mathcal{O}|=2$ and is strictly smaller for every $|\mathcal{O}|\geq3$.
	\begin{proposition}\label{prop:haar_exact}
		Let $n=2$, $w$ prime, and $\Xobs\sim\mathrm{Unif}(\mathbb{Z}_w^2\setminus\{0\})^{|\mathcal{O}|}$
		(columns sampled uniformly from nonzero vectors).
		The probability that the Haar condition holds is
		\[
		P(\text{Haar holds}) \;=\; \prod_{j=0}^{|\mathcal{O}|-1}\frac{w+1-j}{w+1}.
		\]
		For $n=2$, $w=29$, $|\mathcal{O}|=5$:
		$P(\text{Haar holds})=\frac{30\cdot29\cdot28\cdot27\cdot26}{30^5}\approx 0.704$,
		so $P(\text{Haar fails})\approx 0.296 < 0.356$ (the union bound).
	\end{proposition}
	\begin{proof}
		Two nonzero vectors in $\mathbb{Z}_w^2$ are linearly dependent iff they define
		the same direction in the projective line $\mathbb{P}^1(\mathbb{Z}_w)$, which has
		exactly $w+1$ distinct points.
		Given $j$ columns already sampled with distinct directions, the probability that
		the $(j+1)$-th column has a new direction is $(w+1-j)/(w+1)$.
		Multiplying over $j=0,\dots,|\mathcal{O}|-1$ gives the stated product;
		the Haar condition for $n=2$ is exactly the requirement that all
		$|\mathcal{O}|$ directions are distinct.
	\end{proof}
	Under the entrywise model of Proposition~\ref{prop:haar_prob} and of the experiments, a zero column also violates the Haar condition, and the same argument gives
	\begin{equation}\label{eq:haar_entrywise}
		P(\text{Haar holds})=\Bigl(1-\frac{1}{w^2}\Bigr)^{|\mathcal{O}|}\prod_{j=0}^{|\mathcal{O}|-1}\frac{w+1-j}{w+1},
	\end{equation}
	that is, $P(\text{Haar fails})=0.300$, $0.418$, $0.535$, $0.644$, $0.739$ and $0.818$ for $|\mathcal{O}|=5,\dots,10$ when $w=29$.
	\begin{remark}\label{rem:haar_suff}
		The Haar condition is sufficient for uniqueness, not necessary: Theorem~\ref{thm:corruptrecovery} needs only $2\kappa\leq d_{\min}(\Xobs)-1$, and $d_{\min}(\Xobs)$ falls below $|\mathcal{O}|-n+1$ by one for each column beyond $n-1$ on the most crowded hyperplane. Section~\ref{sec:results} reports how often this weaker condition holds in the experiments.
	\end{remark}
	The Haar condition (every sub-matrix invertible) is considerably stronger
	than the classical full-rank requirement of Theorem~\ref{thm:probability};
	the next lemma makes this comparison precise before we turn to the main
	recovery theorem.
	\begin{lemma}\label{lem:haar-implies-rank}
		If $\Xobs\in\mathbb{Z}_w^{n\times|\mathcal{O}|}$ satisfies the Haar condition, then
		$\mathrm{rank}(\Xobs)=n$. Consequently, under any probability measure placed on
		$\Xobs$,
		\[
		P(\text{Haar condition holds}) \;\leq\; P(\mathrm{rank}(\Xobs)=n).
		\]
	\end{lemma}
	\begin{proof}
		Since $|\mathcal{O}|\geq n$, the Haar condition provides an invertible $n\times n$ sub-matrix, so $\mathrm{rank}(\Xobs)=n$. Hence $\{\text{Haar holds}\}\subseteq\{\mathrm{rank}(\Xobs)=n\}$, and the inequality holds for every probability measure on $\Xobs$.
	\end{proof}
	The Haar condition also bounds the number of blocks: for $n\geq2$ it makes the columns of $\Xobs$ pairwise linearly independent, hence distinct, and for prime $w$ and $2\leq n\leq w$ a set of vectors of $\mathbb{Z}_w^n$ in which every $n$ are linearly independent has at most $w+1$ elements~\cite{ball1}, so the Haar condition can hold only when $|\mathcal{O}|\leq w+1$, that is, $|\mathcal{O}|\leq30$ for $w=29$.
	The lemma also clarifies how the probabilities computed so far relate to one another. The exact Haar probability of Proposition~\ref{prop:haar_exact} and the full-rank probability $p_n(w,|\mathcal{O}|)$ of Theorem~\ref{thm:probability} are derived under different sampling models, entrywise uniform over $\{0,\dots,w-1\}$ in the latter and columns drawn uniformly from nonzero vectors in the former, so they should not be compared as raw numbers. Within any single model, however, Lemma~\ref{lem:haar-implies-rank} gives $P(\text{Haar fails})\geq 1-p_n(w,|\mathcal{O}|)$ at every $|\mathcal{O}|$, and the empirical Haar-failure rates of Table~\ref{tab:haar} respect it.

	Four conditions on $\Xobs$ are now in play, and they form one chain. The Haar condition (Definition~\ref{def:haar}) implies $\mathrm{rank}(\Xobs)=n$ (Lemma~\ref{lem:haar-implies-rank}), and $\mathrm{rank}(\Xobs)=n$ holds exactly when $\Xobs$ contains an invertible $n\times n$ sub-matrix (Theorem~\ref{thm:probability}); in the noiseless case this already makes $\hat{A}$ the unique solution of (RFP) (Theorem~\ref{thm:solssub}). Invertibility of $\Xobs\Xobs^\top$ implies $\mathrm{rank}(\Xobs)=n$ (proof of Theorem~\ref{thm:solsequiv}), so Theorems~\ref{thm:solsequiv} and~\ref{thm:NRA_pseudo} are the special cases of Theorems~\ref{thm:solssub} and~\ref{thm:NRA_sub} in which the Gram matrix is invertible; over a finite field the converse fails, since self-orthogonal columns are possible. The Type~I/Type~II split in Table~\ref{tab:NRA} therefore records which formula computes $\hat{A}$, not whether $\hat{A}$ is determined: Type~I accounts for most trials, Type~II for the rest, and both terminate NRA in one iteration.
	The sufficient conditions above cover one side of the corrupted-recovery
	guarantee still to come. The other side is how tight the sparsity bound
	$\kappa\leq\lfloor(|\mathcal{O}|-n)/2\rfloor$ itself is: the following
	proposition shows the bound cannot be loosened even by one, exhibiting
	an explicit tie at exactly one corruption past it.
	\begin{proposition}\label{prop:tight-kappa}
		Fix $n=2$ and let $w$ be an odd prime with $w>|\mathcal{O}|$ (in
		particular $w=29$). For every $|\mathcal{O}|\geq 4$, let
		$\kappa_{\max}=\lfloor(|\mathcal{O}|-2)/2\rfloor$ be the sparsity bound at $n=2$ under which the exact-recovery guarantee stated below holds, and set $\kappa'=\kappa_{\max}+1$. There
		exist an invertible key $\hat A$, a Haar-satisfying plaintext matrix
		$\Xobs$, an invertible $B\neq\hat A$, and a corruption $\mathcal{C}$ with
		$\|\mathcal{C}\|_\delta=\kappa'$, such that
		$\|\Ytobs-B\Xobs\|_\delta=\|\Ytobs-\hat A\Xobs\|_\delta=\kappa'$: the two
		matrices tie exactly. Hence the bound $\kappa\leq\kappa_{\max}$ cannot be
		relaxed to $\kappa_{\max}+1$ without losing uniqueness in general.
	\end{proposition}
	\begin{proof}
		Let $\hat A$ be \emph{any} invertible $2\times2$ matrix over
		$\mathbb{Z}_w$. Write $e_1=(1,0)^\top$, and set
		\[
		u=\hat Ae_1,\qquad v=e_1,\qquad B=\hat A+uv^\top=\hat A\bigl(I+e_1e_1^\top\bigr).
		\]
		By the matrix determinant lemma,
		$\det\bigl(I+e_1e_1^\top\bigr)=1+e_1^\top e_1=2$, so
		$\det B=2\det\hat A$; since $w$ is odd, $2\not\equiv0\pmod w$, so $B$ is
		invertible. Also $B\neq\hat A$, since $u=\hat Ae_1\neq0$ ($\hat A$ is
		invertible).
		
		For any $x=(x_1,x_2)^\top\in\mathbb{Z}_w^2$,
		\[
		Bx-\hat Ax=(v^\top x)\,u=x_1\,\hat Ae_1,
		\]
		and $\hat Ae_1\neq0$, so $Bx=\hat Ax$ exactly when $x_1=0$, and
		$Bx\neq\hat Ax$ whenever $x_1\neq0$.
		
		Choose plaintext columns $x^{(j)}=(1,j)^\top\in\mathbb{Z}_w^2$ for
		$j=1,\dots,2\kappa'$, and, if $|\mathcal{O}|-2$ is odd, one further column
		$x^{(0)}=(0,1)^\top$; this gives exactly $|\mathcal{O}|$ columns. Since
		$w>|\mathcal{O}|\geq2\kappa'$, any two columns $x^{(i)},x^{(j)}$ with
		$i,j\in\{1,\dots,2\kappa'\}$, $i\neq j$, satisfy
		$\det[x^{(i)}\ x^{(j)}]=j-i\not\equiv0\pmod w$, and
		$\det[x^{(0)}\ x^{(j)}]=-1\neq0$ for every $j$; every pair of columns is
		independent, so $\Xobs$ satisfies the Haar condition
		(Definition~\ref{def:haar}).
		
		Set $\Yobs=\hat A\Xobs$, and define $\Ytobs$ by corrupting exactly the
		first $\kappa'$ columns to the value $B$ would have produced:
		$\widetilde{y}^{(j)}=Bx^{(j)}$ for $j=1,\dots,\kappa'$, and
		$\widetilde{y}^{(j)}=\hat Ax^{(j)}$ (uncorrupted) for every remaining
		column. Since $x_1^{(j)}=1\neq0$ for $j\leq\kappa'$, $Bx^{(j)}\neq\hat
		Ax^{(j)}$, so this is a genuine corruption of exactly $\kappa'$ blocks:
		$\|\mathcal{C}\|_\delta=\kappa'$.
		
		Comparing losses column by column:
		\begin{itemize}
			\item Columns $j=1,\dots,\kappa'$ (corrupted): $\hat Ax^{(j)}\neq
			\widetilde{y}^{(j)}=Bx^{(j)}$, so $\hat A$ mismatches and $B$ matches:
			this contributes $1$ to $\hat A$'s loss, $0$ to $B$'s.
			\item Columns $j=\kappa'+1,\dots,2\kappa'$ (clean, $x_1=1\neq0$):
			$\widetilde{y}^{(j)}=\hat Ax^{(j)}$, so $\hat A$ matches; and since
			$x_1^{(j)}\neq0$, $Bx^{(j)}\neq\hat Ax^{(j)}=\widetilde{y}^{(j)}$, so $B$
			mismatches: this contributes $0$ to $\hat A$'s loss, $1$ to $B$'s.
			\item The padding column $x^{(0)}=(0,1)^\top$, if present (clean,
			$x_1=0$): both $\hat Ax^{(0)}=\widetilde{y}^{(0)}$ and
			$Bx^{(0)}=\hat Ax^{(0)}$ (since $x_1=0$), so it contributes $0$ to both
			losses.
		\end{itemize}
		Summing, $\|\Ytobs-\hat A\Xobs\|_\delta=\kappa'$ and
		$\|\Ytobs-B\Xobs\|_\delta=\kappa'$: an exact tie, as claimed, for every
		invertible $\hat A$ and every $|\mathcal{O}|\geq4$ satisfying
		$w>|\mathcal{O}|$.
		
	\end{proof}
	Proposition~\ref{prop:tight-all}, after Theorem~\ref{thm:corruptrecovery}, extends this construction to every $n\geq2$ and every plaintext matrix, without the hypothesis $w>|\mathcal{O}|$: one corruption past the radius of Theorem~\ref{thm:corruptrecovery}, some invertible $B\neq\hat{A}$ fits the observations at least as well as $\hat{A}$. The construction above is abstract; instantiating it on the paper's own
	running example makes the tie concrete and checkable by hand.
	\begin{example}
		Take $\hat A=\begin{bmatrix}3&4\\3&11\end{bmatrix}$ (the running
		example's key, $\det\hat A=21\pmod{29}$) and $|\mathcal{O}|=6$, so
		$\kappa_{\max}=2$ and $\kappa'=3$. Following the construction,
		$u=\hat Ae_1=(3,3)^\top$ and
		\[
		B=\hat A+ue_1^\top=\begin{bmatrix}3&4\\3&11\end{bmatrix}+
		\begin{bmatrix}3&0\\3&0\end{bmatrix}=\begin{bmatrix}6&4\\6&11\end{bmatrix},
		\qquad \det B=2\cdot21=42\equiv13\pmod{29}.
		\]
		Taking $x^{(j)}=(1,j)^\top$ for $j=1,\dots,6$,
		\[
		\begin{array}{c|cccccc}
			j & 1&2&3&4&5&6\\\hline
			\hat Ax^{(j)} & (7,14)&(11,25)&(15,7)&(19,18)&(23,0)&(27,11)\\
			Bx^{(j)} & (10,17)&(14,28)&(18,10)&(22,21)&(26,3)&(1,14)
		\end{array}
		\]
		Corrupting columns $1$--$3$ to $Bx^{(j)}$ and leaving columns $4$--$6$
		clean gives $\|\mathcal{C}\|_\delta=3>\kappa_{\max}=2$, and both
		$\|\Ytobs-\hat A\Xobs\|_\delta=3$ and $\|\Ytobs-B\Xobs\|_\delta=3$: an
		exact tie at exactly one block of corruption more than
		Theorem~\ref{thm:corruptrecovery} guarantees.
	\end{example}
	The bound above is exactly tight for every $n\geq2$ and every plaintext matrix (Proposition~\ref{prop:tight-all}); Proposition~\ref{prop:tight-kappa} and the example after it give an explicit Haar-satisfying instance for $n=2$ that can be checked by hand. The paper's main recovery guarantee
	combines the Haar condition with this unimprovable sparsity bound,
	extending Theorems~\ref{thm:solsequiv} and~\ref{thm:solssub} to the
	corrupted-observation setting:
	\begin{theorem}\label{thm:corruptrecovery}
		Suppose $\|\mathcal{C}\|_\delta=\kappa$ and $2\kappa\leq d_{\min}(\Xobs)-1$. Then $\hat{A}$ is the unique matrix in $\mathbb{Z}_w^{n\times n}$ minimizing $\|\Ytobs-A\Xobs\|_\delta$, with minimum value $\kappa$. In particular, the first solve of (P$_0$) in CRA returns $\hat{A}$, and CRA stops without an exclusion step. Under the Haar condition, $d_{\min}(\Xobs)=|\mathcal{O}|-n+1$ and the hypothesis reads $\kappa\leq\lfloor(|\mathcal{O}|-n)/2\rfloor$.
	\end{theorem}
	\begin{proof}
		Since $\Ytobs=\hat{A}\Xobs+\mathcal{C}$, the key $\hat{A}$ attains the value $\|\mathcal{C}\|_\delta=\kappa$. Let $B\in\mathbb{Z}_w^{n\times n}$ with $B\neq\hat{A}$, and set $\rho=\|\Ytobs-B\Xobs\|_\delta$. Then $(B-\hat{A})\Xobs=\mathcal{C}-(\Ytobs-B\Xobs)$, and Lemma~\ref{lem:subadditive} together with Lemma~\ref{lem:mindist} gives
		\[
		d_{\min}(\Xobs)\leq\|(B-\hat{A})\Xobs\|_\delta\leq\kappa+\rho .
		\]
		Hence $\rho\geq d_{\min}(\Xobs)-\kappa\geq\kappa+1$ for every $B\neq\hat{A}$, singular or not. The first solve of (P$_0$) in CRA returns a minimizer over $\mathbb{Z}_w^{n\times n}$, which is therefore $\hat{A}$; since $\hat{A}$ is invertible, CRA stops at once.
	\end{proof}
	The hypothesis of Theorem~\ref{thm:corruptrecovery} cannot be weakened, for any block size $n\geq2$ and any plaintext.
	\begin{proposition}\label{prop:tight-all}
		Let $n\geq2$, let $\hat{A}$ be invertible, and let $\Xobs$ be any plaintext matrix with $d_{\min}(\Xobs)\geq1$. For every $\kappa$ with $d_{\min}(\Xobs)/2\leq\kappa\leq d_{\min}(\Xobs)$ there exist an invertible $B\neq\hat{A}$ and a corruption $\mathcal{C}$ with $\|\mathcal{C}\|_\delta=\kappa$ such that $\|\Ytobs-B\Xobs\|_\delta=d_{\min}(\Xobs)-\kappa\leq\kappa=\|\Ytobs-\hat{A}\Xobs\|_\delta$.
	\end{proposition}
	\begin{proof}
		Let $h\neq0$ be normal to a hyperplane that contains $s(\Xobs)$ columns of $\Xobs$, and let $T$ be a set of $\kappa$ of the remaining $d_{\min}(\Xobs)$ columns. The row vector $h^\top\hat{A}^{-1}$ is nonzero, because $h\neq0$ and $\hat{A}^{-1}$ is invertible, so the solutions $u\in\mathbb{Z}_w^n$ of $h^\top\hat{A}^{-1}u\equiv0$ form a subspace of dimension $n-1$; since $n\geq2$, this subspace contains some $u\neq0$. Put $B=\hat{A}+uh^\top$. By the matrix determinant lemma, $\det B=\det\hat{A}\,(1+h^\top\hat{A}^{-1}u)\equiv\det\hat{A}\not\equiv0$, so $B$ is invertible, and $B\neq\hat{A}$. Corrupt exactly the columns $k\in T$ by $c^k=(h^\top x^k)\,u$, which is nonzero because $x^k$ lies outside the hyperplane. Then $Bx^k=\hat{A}x^k+(h^\top x^k)u$ equals the observed block for every $k\in T$ and for every column in the hyperplane, and differs from it for the other $d_{\min}(\Xobs)-\kappa$ columns, while $\hat{A}$ differs from the observed block exactly on $T$.
	\end{proof}
	The guarantee of Theorem~\ref{thm:corruptrecovery} is also attained without a MILP solver.
	\begin{proposition}\label{prop:isd}
		For every invertible $n\times n$ sub-matrix $\mathbb{X}$ of $\Xobs$, with $\mathbb{Y}$ the corresponding columns of $\Ytobs$, form $B=\mathbb{Y}\mathbb{X}^{-1}$, and let $B^\star$ be an invertible candidate of least loss $\|\Ytobs-B\Xobs\|_\delta$. Under the hypothesis of Theorem~\ref{thm:corruptrecovery}, $B^\star=\hat{A}$. The procedure uses at most $\binom{|\mathcal{O}|}{n}$ inversions and loss evaluations, that is $O\bigl(\binom{|\mathcal{O}|}{n}(n^3+n^2|\mathcal{O}|)\bigr)$ operations over $\mathbb{Z}_w$, which is polynomial in $|\mathcal{O}|$ for fixed $n$; it is the information-set decoding of~\cite{prange1}.
	\end{proposition}
	\begin{proof}
		At least $|\mathcal{O}|-\kappa$ blocks of $\Ytobs$ are uncorrupted. They do not all lie in one hyperplane, since otherwise $|\mathcal{O}|-\kappa\leq s(\Xobs)$, that is $d_{\min}(\Xobs)\leq\kappa$, against $2\kappa\leq d_{\min}(\Xobs)-1$. Hence $n$ of them form an invertible sub-matrix $\mathbb{X}$, for which $\mathbb{Y}=\hat{A}\mathbb{X}$ and $B=\hat{A}$. By Theorem~\ref{thm:corruptrecovery} every other matrix has a larger loss, so the candidate of least loss is $\hat{A}$.
	\end{proof}
	The hypothesis of Theorem~\ref{thm:corruptrecovery} involves the unknown $\kappa$, but uniqueness of a decoded key can be certified from the output.
	\begin{proposition}\label{prop:certificate}
		Let $B\in\mathbb{Z}_w^{n\times n}$ have loss $L=\|\Ytobs-B\Xobs\|_\delta$ with $2L\leq d_{\min}(\Xobs)-1$. Then $B$ is the unique matrix of loss at most $L$. If moreover $2\kappa\leq d_{\min}(\Xobs)-1$, then $B=\hat{A}$.
	\end{proposition}
	\begin{proof}
		Let $B'\neq B$ have loss at most $L$. By Lemma~\ref{lem:subadditive} and Lemma~\ref{lem:mindist}, $d_{\min}(\Xobs)\leq\|(B'-B)\Xobs\|_\delta\leq\|\Ytobs-B\Xobs\|_\delta+\|\Ytobs-B'\Xobs\|_\delta\leq 2L$, which contradicts $2L\leq d_{\min}(\Xobs)-1$. If $2\kappa\leq d_{\min}(\Xobs)-1$, then $\hat{A}$ is the unique minimizer by Theorem~\ref{thm:corruptrecovery}, with loss $\kappa$, so $\kappa\leq L$. Hence $\hat{A}$ has loss at most $L$, and $B=\hat{A}$ by the first part.
	\end{proof}
	The quantity $d_{\min}(\Xobs)$ depends on the plaintext alone; for $n=2$ it is $|\mathcal{O}|$ minus the largest number of blocks on one of the $w+1$ lines through the origin, a zero block counting for every line.
	\begin{remark}\label{rem:plainerr}
		If the observed plaintext block of pair $k$ is $x'^k\neq x^k$ while its ciphertext block is correct, then $y^k=\hat{A}x'^k+\hat{A}(x^k-x'^k)$, and the second term is nonzero because $\hat{A}$ is invertible. With respect to the observed plaintext matrix, such a pair is therefore a corrupted block. In general, let $X'$ be the observed plaintext matrix, with columns $x'^k$, and let $\mathcal{C}'=\Ytobs-\hat{A}X'$. The $k$-th column of $\mathcal{C}'$ is zero when neither block of pair $k$ is wrong, so $\|\mathcal{C}'\|_\delta$ is at most the number $\kappa'$ of pairs in which the plaintext block, the ciphertext block, or both are wrong; it is smaller when both blocks of some pair are wrong and the observed ciphertext block of that pair equals $\hat{A}x'^k$. Theorem~\ref{thm:corruptrecovery} and Propositions~\ref{prop:isd} and~\ref{prop:certificate} hold with $X'$ in place of $\Xobs$ and $\|\mathcal{C}'\|_\delta$ in place of $\kappa$. In particular, if $2\kappa'\leq d_{\min}(X')-1$, then $\hat{A}$ is the unique minimizer of $\|\Ytobs-AX'\|_\delta$ over $A\in\mathbb{Z}_w^{n\times n}$, and both the first solve of (P$_0$) in CRA and exhaustive subset decoding return it. This covers known-plaintext attacks in which part of the guessed plaintext is incorrect.
	\end{remark}
	\begin{remark}\label{rem:coding}
		Theorem~\ref{thm:corruptrecovery} is the classical unique-decoding bound~\cite{macwilliams1} for the code spanned by the rows of $\Xobs$, applied to $n$-fold interleaved codewords and burst errors. Fix a Haar-satisfying
		$\Xobs$ and consider the codebook $
		\{A\Xobs \bmod w : A\in\mathrm{GL}(n,w)\}\subset\mathbb{Z}_w^{n\times|\mathcal{O}|}$,
		i.e.\ every invertible key matrix's noiseless ciphertext, indexed by $A$.
		Under the Haar condition, two distinct codewords $A\Xobs$ and $B\Xobs$ can agree on at
		most $n-1$ columns: agreement on $n$ or more columns would exhibit an
		invertible $n\times n$ sub-matrix on which $A$ and $B$ coincide (the Haar
		condition guarantees such a sub-matrix exists among any $n$ columns), forcing
		$A=B$. Equivalently, any two distinct codewords differ in \emph{at least}
		$|\mathcal{O}|-n+1$ of their $|\mathcal{O}|$ columns: the codebook has column-Hamming minimum distance
		$d_{\min}\geq|\mathcal{O}|-n+1$. Unique decoding from $\kappa$ column errors
		is possible exactly when $\kappa\leq\lfloor(d_{\min}-1)/2\rfloor$, the
		classical bound for minimum-distance decoding of a block code; substituting
		$d_{\min}=|\mathcal{O}|-n+1$ recovers
		$\kappa\leq\lfloor(|\mathcal{O}|-n)/2\rfloor$ exactly: Theorem
		\ref{thm:corruptrecovery}'s sparsity bound is the Hill-cipher instance of
		this bound, with $\Ytobs$ playing the role of a received word and CRA
		playing the role of a (minimum-distance, rather than syndrome-based)
		decoder. This is the same correspondence Remark~\ref{rem:sparse} draws
		between the Haar condition and the \emph{spark} condition of sparse
		recovery, viewed instead through a coding lens: general position of every
		$n$ columns is simultaneously what gives compressed sensing its recovery
		guarantee and what gives a code its minimum distance.
	\end{remark}
	Theorem~\ref{thm:corruptrecovery} holds for every plaintext matrix and every corruption of $\kappa$ blocks, and Proposition~\ref{prop:tight-all} shows that its radius cannot be enlarged without further assumptions. When the plaintext and the errors are random, as in the experiments of Section~\ref{sec:results}, the true key remains the unique minimizer far beyond this radius. For $1\leq r\leq n$ let
	\begin{equation}\label{eq:rankcount}
		M_r(n,w)=\prod_{i=0}^{r-1}\frac{(w^n-w^i)^2}{w^r-w^i}
	\end{equation}
	be the number of $n\times n$ matrices of rank $r$ over $\mathbb{Z}_w$. Such a matrix is determined by its column space, which is one of the $\prod_{i=0}^{r-1}(w^n-w^i)/(w^r-w^i)$ subspaces of dimension $r$ of $\mathbb{Z}_w^n$, together with a surjective linear map from $\mathbb{Z}_w^n$ onto that subspace, of which there are $\prod_{i=0}^{r-1}(w^n-w^i)$, the number of $r\times n$ matrices of rank $r$. Every nonzero matrix has exactly one rank $r\in\{1,\dots,n\}$, so $\sum_{r=1}^{n}M_r(n,w)=w^{n^2}-1$. Let also
	\begin{equation}\label{eq:pr}
		p_r=\frac{1-w^{-r}}{w^n-1},\qquad r=1,\dots,n .
	\end{equation}
	\begin{proposition}\label{prop:random}
		Let $w$ be prime, $n\geq1$ and $0\leq\kappa\leq|\mathcal{O}|$. Suppose that the columns $x^k$ of $\Xobs$ are independent and uniformly distributed on $\mathbb{Z}_w^n$, that the set $\mathcal{T}\subseteq\mathcal{O}$ of the $\kappa$ corrupted blocks is independent of $\Xobs$, and that, given $\mathcal{T}$, the nonzero columns $c^k$, $k\in\mathcal{T}$, of $\mathcal{C}$ are independent of each other and of $\Xobs$ and uniformly distributed on $\mathbb{Z}_w^n\setminus\{0\}$. Let $\mathcal{F}$ be the event that some $B\in\mathbb{Z}_w^{n\times n}$ with $B\neq\hat{A}$ satisfies $\|\Ytobs-B\Xobs\|_\delta\leq\kappa$. Then, for every invertible $\hat{A}$,
		\begin{equation}\label{eq:beta}
			\begin{aligned}
			P(\mathcal{F})\;\leq\;\beta(n,w,|\mathcal{O}|,\kappa)
			&=\sum_{r=1}^{n}M_r(n,w)\sum_{j=\max(0,\,|\mathcal{O}|-2\kappa)}^{|\mathcal{O}|-\kappa}\binom{|\mathcal{O}|-\kappa}{j}\\
			&\qquad\times\binom{\kappa}{|\mathcal{O}|-\kappa-j}\,w^{-rj}\,p_r^{\,|\mathcal{O}|-\kappa-j}.
			\end{aligned}
		\end{equation}
		Outside $\mathcal{F}$, $\hat{A}$ is the unique matrix in $\mathbb{Z}_w^{n\times n}$ minimizing $\|\Ytobs-A\Xobs\|_\delta$, with minimum value $\kappa$, and exhaustive subset decoding (Proposition~\ref{prop:isd}) returns $\hat{A}$.
	\end{proposition}
	\begin{proof}
		Write $\widetilde{y}^k$ for the $k$-th column of $\Ytobs$, so that $\widetilde{y}^k=\hat{A}x^k+c^k$ for $k\in\mathcal{T}$ and $\widetilde{y}^k=\hat{A}x^k$ for $k\in\mathcal{O}\setminus\mathcal{T}$, and say that a matrix $B$ \emph{matches} block $k$ when $\widetilde{y}^k-Bx^k\equiv0\pmod w$. The loss $\|\Ytobs-B\Xobs\|_\delta$ is then the number of blocks that $B$ does not match. The key itself matches exactly the uncorrupted blocks: for $k\in\mathcal{T}$ we have $\widetilde{y}^k-\hat{A}x^k=c^k\not\equiv0$, and for $k\in\mathcal{O}\setminus\mathcal{T}$ we have $\widetilde{y}^k-\hat{A}x^k=0$, so that $\|\Ytobs-\hat{A}\Xobs\|_\delta=|\mathcal{T}|=\kappa$.

		Now take $B\neq\hat{A}$ and put $D=B-\hat{A}\neq0$. For every $k\in\mathcal{O}$,
		\[
			\widetilde{y}^k-Bx^k=\bigl(\widetilde{y}^k-\hat{A}x^k\bigr)-Dx^k,
		\]
		which equals $c^k-Dx^k$ when $k\in\mathcal{T}$ and $-Dx^k$ when $k\in\mathcal{O}\setminus\mathcal{T}$. Thus $B$ matches an uncorrupted block $k$ exactly when $Dx^k\equiv0$, and a corrupted block $k$ exactly when $Dx^k\equiv c^k$. If $\|\Ytobs-B\Xobs\|_\delta\leq\kappa$, then $B$ matches at least $|\mathcal{O}|-\kappa$ blocks, and in particular every block of some set $S\subseteq\mathcal{O}$ with $|S|=|\mathcal{O}|-\kappa$. Consequently
		\[
			\mathcal{F}\subseteq\bigcup_{D\in\mathbb{Z}_w^{n\times n}\setminus\{0\}}\ \bigcup_{S\subseteq\mathcal{O},\ |S|=|\mathcal{O}|-\kappa}\mathcal{E}_{D,S},
		\]
		where $\mathcal{E}_{D,S}$ denotes the event that $Dx^k\equiv0$ for every $k\in S\setminus\mathcal{T}$ and $Dx^k\equiv c^k$ for every $k\in S\cap\mathcal{T}$.

		To bound the probability of $\mathcal{E}_{D,S}$, we condition on $\mathcal{T}$. By assumption, given $\mathcal{T}$, the columns $x^k$, $k\in\mathcal{O}$, are still independent and uniformly distributed on $\mathbb{Z}_w^n$, and the vectors $c^k$, $k\in\mathcal{T}$, are independent of each other and of $\Xobs$ and uniformly distributed on $\mathbb{Z}_w^n\setminus\{0\}$. Let $D$ have rank $r$. Since $x^k$ is uniform on $\mathbb{Z}_w^n$ and $\ker D$ is a subspace of dimension $n-r$, an uncorrupted block $k\in S\setminus\mathcal{T}$ satisfies
		\[
			P\bigl(Dx^k\equiv0\bigr)=\frac{|\ker D|}{w^n}=\frac{w^{n-r}}{w^n}=w^{-r}.
		\]
		Since $c^k$ is uniform on $\mathbb{Z}_w^n\setminus\{0\}$ and independent of $x^k$, a corrupted block $k\in S\cap\mathcal{T}$ satisfies
		\[
			\begin{aligned}
			P\bigl(Dx^k\equiv c^k\bigr)&=\sum_{v\in\mathbb{Z}_w^n\setminus\{0\}}P\bigl(c^k=v\bigr)\,P\bigl(Dx^k\equiv v\bigr)=\frac{1}{w^n-1}\sum_{v\in\mathbb{Z}_w^n\setminus\{0\}}P\bigl(Dx^k\equiv v\bigr)\\
			&=\frac{1-P\bigl(Dx^k\equiv0\bigr)}{w^n-1}=\frac{1-w^{-r}}{w^n-1}=p_r .
			\end{aligned}
		\]
		These events involve disjoint collections of independent random vectors, namely $x^k$ for $k\in S\setminus\mathcal{T}$ and the pair $(x^k,c^k)$ for $k\in S\cap\mathcal{T}$, so they are independent and
		\[
			P\bigl(\mathcal{E}_{D,S}\mid\mathcal{T}\bigr)=\bigl(w^{-r}\bigr)^{|S\setminus\mathcal{T}|}\,p_r^{\,|S\cap\mathcal{T}|}.
		\]

		It remains to count the pairs $(D,S)$. With $j=|S\setminus\mathcal{T}|$ we have $|S\cap\mathcal{T}|=|\mathcal{O}|-\kappa-j$. The set $S\setminus\mathcal{T}$ lies in $\mathcal{O}\setminus\mathcal{T}$, which has $|\mathcal{O}|-\kappa$ elements, and $S\cap\mathcal{T}$ lies in $\mathcal{T}$, which has $\kappa$ elements; hence $0\leq j\leq|\mathcal{O}|-\kappa$ and $|\mathcal{O}|-\kappa-j\leq\kappa$, that is, $\max(0,|\mathcal{O}|-2\kappa)\leq j\leq|\mathcal{O}|-\kappa$, and for each such $j$ there are $\binom{|\mathcal{O}|-\kappa}{j}\binom{\kappa}{|\mathcal{O}|-\kappa-j}$ sets $S$. By~\eqref{eq:rankcount} there are $M_r(n,w)$ matrices $D$ of rank $r$. The union bound therefore gives
		\[
			\begin{aligned}
			P\bigl(\mathcal{F}\mid\mathcal{T}\bigr)&\leq\sum_{D\neq0}\ \sum_{|S|=|\mathcal{O}|-\kappa}P\bigl(\mathcal{E}_{D,S}\mid\mathcal{T}\bigr)\\
			&=\sum_{r=1}^{n}M_r(n,w)\sum_{j=\max(0,\,|\mathcal{O}|-2\kappa)}^{|\mathcal{O}|-\kappa}\binom{|\mathcal{O}|-\kappa}{j}\binom{\kappa}{|\mathcal{O}|-\kappa-j}\,w^{-rj}\,p_r^{\,|\mathcal{O}|-\kappa-j}\\
			&=\beta(n,w,|\mathcal{O}|,\kappa),
			\end{aligned}
		\]
		and since the right-hand side does not depend on $\mathcal{T}$, also $P(\mathcal{F})\leq\beta(n,w,|\mathcal{O}|,\kappa)$.

		Suppose finally that $\mathcal{F}$ does not occur. Then every $B\neq\hat{A}$ has loss greater than $\kappa$, while $\hat{A}$ has loss $\kappa$, so $\hat{A}$ is the unique minimizer, with minimum value $\kappa$. Moreover, the uncorrupted blocks cannot all lie in one hyperplane $\{x\in\mathbb{Z}_w^n:h^\top x\equiv0\}$ with $h\neq0$. Otherwise, for any $u\in\mathbb{Z}_w^n\setminus\{0\}$ the matrix $D=uh^\top\neq0$ would satisfy $Dx^k=(h^\top x^k)\,u\equiv0$ for every $k\in\mathcal{O}\setminus\mathcal{T}$, so that $B=\hat{A}+D$ would match all $|\mathcal{O}|-\kappa$ uncorrupted blocks, its loss would be at most $\kappa$, and $\mathcal{F}$ would occur. The uncorrupted blocks therefore span $\mathbb{Z}_w^n$, and $n$ of them form an invertible sub-matrix $\mathbb{X}$ whose columns in $\Ytobs$ are $\mathbb{Y}=\hat{A}\mathbb{X}$. Exhaustive subset decoding thus examines the candidate $\mathbb{Y}\mathbb{X}^{-1}=\hat{A}$, which is invertible, and because every other candidate has a larger loss, it returns $\hat{A}$.
	\end{proof}
	Outside $\mathcal{F}$ the first solve of (P$_0$) in CRA also returns $\hat{A}$, provided the solver certifies its optimum. The bound~\eqref{eq:beta} decays exponentially in $|\mathcal{O}|$ as long as the corrupted share stays below a threshold. Write $H(t)=-t\ln t-(1-t)\ln(1-t)$ for $0<t<1$ and $H(0)=H(1)=0$, and, for $0<\theta<1$, $1\leq r\leq n$ and $\alpha\in I(\theta)=[\max(0,1-2\theta),\,1-\theta]$, let
	\begin{equation}\label{eq:phi}
		\varphi_r(\alpha,\theta)=(1-\theta)\,H\Bigl(\frac{\alpha}{1-\theta}\Bigr)+\theta\,H\Bigl(\frac{1-\theta-\alpha}{\theta}\Bigr)-\alpha\,r\ln w+(1-\theta-\alpha)\ln p_r ,
	\end{equation}
	let $g(\theta)=\max_{1\leq r\leq n}\max_{\alpha\in I(\theta)}\varphi_r(\alpha,\theta)$, and let $\theta^*(n,w)=\inf\{\theta\in(0,1):g(\theta)\geq0\}$.
	\begin{corollary}\label{cor:threshold}
		Under the assumptions of Proposition~\ref{prop:random}, for every $\kappa$ with $1\leq\kappa\leq|\mathcal{O}|-1$,
		\begin{equation}\label{eq:betaexp}
			\beta(n,w,|\mathcal{O}|,\kappa)\leq\bigl(|\mathcal{O}|-\kappa+1\bigr)\bigl(w^{n^2}-1\bigr)\exp\Bigl(|\mathcal{O}|\;g\bigl(\kappa/|\mathcal{O}|\bigr)\Bigr).
		\end{equation}
		Consequently, let the number of corrupted blocks depend on the number of observed blocks, $\kappa=\kappa(|\mathcal{O}|)$, so that the corrupted share satisfies $\kappa(|\mathcal{O}|)/|\mathcal{O}|\to\theta$ as $|\mathcal{O}|\to\infty$, with $0<\theta<\theta^*(n,w)$. Then $g(\theta)<0$, and there is $N_0$ such that $P(\mathcal{F})\leq\bigl(|\mathcal{O}|+1\bigr)\bigl(w^{n^2}-1\bigr)\exp\bigl(|\mathcal{O}|\,g(\theta)/2\bigr)$ for every $|\mathcal{O}|\geq N_0$; in particular $P(\mathcal{F})\to0$ exponentially fast in $|\mathcal{O}|$.
	\end{corollary}
	\begin{proof}
		The estimate rests on an elementary bound for binomial coefficients. Let $a\geq1$ and $0\leq b\leq a$ be integers. If $0<b<a$, the binomial theorem with $t=b/a$ gives $1=\bigl(t+(1-t)\bigr)^a\geq\binom{a}{b}t^b(1-t)^{a-b}$, and therefore
		\[
			\begin{aligned}
			\binom{a}{b}&\leq t^{-b}(1-t)^{-(a-b)}=\exp\bigl(-b\ln t-(a-b)\ln(1-t)\bigr)\\
			&=\exp\Bigl(a\Bigl(-\frac{b}{a}\ln\frac{b}{a}-\Bigl(1-\frac{b}{a}\Bigr)\ln\Bigl(1-\frac{b}{a}\Bigr)\Bigr)\Bigr)=\exp\bigl(a\,H(b/a)\bigr);
			\end{aligned}
		\]
		if $b\in\{0,a\}$, both sides equal $1$. Hence $\binom{a}{b}\leq\exp\bigl(a\,H(b/a)\bigr)$ for all $0\leq b\leq a$.

		We apply this bound to each term of~\eqref{eq:beta}. Let $\theta=\kappa/|\mathcal{O}|$, so that $0<\theta<1$, and for an index $j$ of~\eqref{eq:beta} let $\alpha=j/|\mathcal{O}|$; the range $\max(0,|\mathcal{O}|-2\kappa)\leq j\leq|\mathcal{O}|-\kappa$ is exactly the condition $\alpha\in I(\theta)$. Taking $a=|\mathcal{O}|-\kappa=(1-\theta)|\mathcal{O}|\geq1$ and $b=j$, and then $a=\kappa=\theta|\mathcal{O}|\geq1$ and $b=|\mathcal{O}|-\kappa-j$, we obtain
		\[
			\binom{|\mathcal{O}|-\kappa}{j}\leq\exp\Bigl(|\mathcal{O}|\,(1-\theta)\,H\Bigl(\frac{\alpha}{1-\theta}\Bigr)\Bigr),\qquad
			\binom{\kappa}{|\mathcal{O}|-\kappa-j}\leq\exp\Bigl(|\mathcal{O}|\,\theta\,H\Bigl(\frac{1-\theta-\alpha}{\theta}\Bigr)\Bigr),
		\]
		while $w^{-rj}=\exp\bigl(-|\mathcal{O}|\,\alpha\,r\ln w\bigr)$ and $p_r^{\,|\mathcal{O}|-\kappa-j}=\exp\bigl(|\mathcal{O}|\,(1-\theta-\alpha)\ln p_r\bigr)$. The term of~\eqref{eq:beta} with indices $r$ and $j$ is therefore at most $M_r(n,w)\exp\bigl(|\mathcal{O}|\,\varphi_r(\alpha,\theta)\bigr)\leq M_r(n,w)\exp\bigl(|\mathcal{O}|\,g(\theta)\bigr)$. For each $r$ there are at most $|\mathcal{O}|-\kappa+1$ indices $j$, and $\sum_{r=1}^{n}M_r(n,w)=w^{n^2}-1$, so summing these bounds gives~\eqref{eq:betaexp}.

		For the limit we need $g$ to be continuous on $(0,1)$. Put $a(\theta)=\max(0,1-2\theta)$, $b(\theta)=1-\theta$ and $\psi_r(s,\theta)=\varphi_r\bigl(a(\theta)+s\,(b(\theta)-a(\theta)),\,\theta\bigr)$ for $s\in[0,1]$, so that $g(\theta)=\max_{1\leq r\leq n}\max_{s\in[0,1]}\psi_r(s,\theta)$. For $0<\theta<1$ and $\alpha\in I(\theta)$ the arguments $\alpha/(1-\theta)$ and $(1-\theta-\alpha)/\theta$ lie in $[0,1]$, where $H$ is continuous; hence $\psi_r$ is continuous on $[0,1]\times(0,1)$ and uniformly continuous on $[0,1]\times[\theta_1,\theta_2]$ whenever $0<\theta_1<\theta_2<1$. For $\theta,\theta'\in[\theta_1,\theta_2]$,
		\[
			\Bigl|\max_{s\in[0,1]}\psi_r(s,\theta)-\max_{s\in[0,1]}\psi_r(s,\theta')\Bigr|\leq\max_{s\in[0,1]}\bigl|\psi_r(s,\theta)-\psi_r(s,\theta')\bigr|,
		\]
		which tends to $0$ as $\theta'\to\theta$, and so $g$ is continuous on $(0,1)$.

		Let now $\kappa/|\mathcal{O}|\to\theta\in\bigl(0,\theta^*(n,w)\bigr)$. Every $\theta'\in(0,1)$ with $g(\theta')\geq0$ satisfies $\theta'\geq\theta^*(n,w)$, so $g(\theta)<0$. By continuity there is $N_0$ such that $1\leq\kappa\leq|\mathcal{O}|-1$ and $g(\kappa/|\mathcal{O}|)\leq g(\theta)/2$ whenever $|\mathcal{O}|\geq N_0$, and for these $|\mathcal{O}|$ Proposition~\ref{prop:random} and~\eqref{eq:betaexp} give
		\[
			P(\mathcal{F})\leq\beta(n,w,|\mathcal{O}|,\kappa)\leq\bigl(|\mathcal{O}|+1\bigr)\bigl(w^{n^2}-1\bigr)\exp\bigl(|\mathcal{O}|\,g(\theta)/2\bigr),
		\]
		which tends to $0$ exponentially fast in $|\mathcal{O}|$.
	\end{proof}
	\begin{remark}\label{rem:random}
		The function $\varphi_r(\cdot,\theta)$ is concave on $I(\theta)$, so $g$ is easy to evaluate; for $w=29$ this gives $\theta^*(2,29)=0.99659$, $\theta^*(3,29)=0.99988$ and $\theta^*(4,29)=0.999996$. The deterministic radius is much smaller. For uniform plaintext each of the $(w^n-1)/(w-1)$ hyperplanes of $\mathbb{Z}_w^n$ contains a uniform vector with probability $w^{n-1}/w^n=1/w$, so by the strong law of large numbers $s(\Xobs)/|\mathcal{O}|\to1/w$ and $d_{\min}(\Xobs)/|\mathcal{O}|\to1-1/w$ almost surely, and the share of corrupted blocks covered by Theorem~\ref{thm:corruptrecovery} tends to $(1-1/w)/2\approx0.483$ at $w=29$. At finite size, $\beta(2,29,|\mathcal{O}|,\kappa)<0.01$ holds up to $\kappa=15$ of $|\mathcal{O}|=20$ blocks, $44$ of $50$, $93$ of $100$ and $192$ of $200$, and Table~\ref{tab:kappa} compares~\eqref{eq:beta} with a simulation at $|\mathcal{O}|=10$. At $|\mathcal{O}|=20$ with $\kappa=15$ and at $|\mathcal{O}|=50$ with $\kappa=44$, a simulation of 20\,000 fresh instances each finds another matrix of loss at most $\kappa$ in $0.20\%$ and $0.090\%$ of the instances, below the bounds of $0.60\%$ and $0.16\%$. Proposition~\ref{prop:random} concerns identifiability and exhaustive subset decoding; recovering the key with CRA beyond the radius still requires the solver to certify the optimum of (P$_0$). The randomness of the errors is essential: for $n\geq2$ and every plaintext matrix with $d_{\min}(\Xobs)\geq1$, Proposition~\ref{prop:tight-all} constructs a corruption of $\kappa\geq d_{\min}(\Xobs)/2$ blocks that makes another invertible key at least as good as $\hat{A}$.
	\end{remark}
	\section{Computational Results}\label{sec:results}
	This section falls into two parts. Sections~\ref{sec:setup}--\ref{sec:plaintext}
	report the paper's core experimental protocol: NRA and CRA at $n=2$ over
	the tested range of $|\mathcal{O}|$ and $\kappa$, the empirical Haar
	statistics, the $n=3$ scaling study, and a check against real English
	plaintext; together these give direct empirical validation of
	Theorems~\ref{thm:NRA_pseudo}, \ref{thm:NRA_sub},
	and~\ref{thm:corruptrecovery} at the scale the paper's formulation-size
	analysis (Section~\ref{sec:milp}) says is reachable.
	Sections~\ref{sec:baseline}--\ref{sec:adversarial} then go beyond that
	protocol with three targeted checks, each isolating one further question
	the core results alone do not answer: whether the MILP is doing more
	than a much simpler method could (Section~\ref{sec:baseline}), how CRA
	degrades once the true
	corruption level exceeds the bound Theorem~\ref{thm:corruptrecovery}
	requires (Section~\ref{sec:kappa_bound}), and how CRA behaves under
	corruption chosen deliberately to defeat it
	rather than placed at random (Section~\ref{sec:adversarial}). Two further
	checks (whether a cheap starting candidate accelerates the solver, and
	whether the $n=2$ results generalize to other prime alphabet sizes)
	support these results but are not needed for them, and are reported
	in Sections~\ref{sec:warmstart} and~\ref{sec:primes}. All CRA experiments use the candidate-removal algorithm of Section~\ref{sec:noise} as specified: (P$_0$) with null-space exclusion on retry, never the determinant-linearized (P). The NRA experiments use the direct computation of Theorems~\ref{thm:NRA_pseudo} and~\ref{thm:NRA_sub} on every instance, which is what Algorithm~1 reduces to when $\mathrm{rank}(\Xobs)=n$; no instance of lower rank occurred.
	\subsection{Experimental Setup}\label{sec:setup}
	All experiments use the 29-symbol alphabet of Table~\ref{tab:alphabet} with block size $n=2$, except Sections~\ref{sec:n3} and~\ref{sec:baseline} ($n=3$ and $n=4$) and Section~\ref{sec:primes} (generic $\mathbb{Z}_{31}$ and $\mathbb{Z}_{127}$ instances). MILP instances are solved with Gurobi 12.0.3~\cite{gurobi} on an Apple M1 (8 cores: 4 performance and 4 efficiency; 16\,GB RAM; macOS 26.6.2) using Gurobi's default thread setting (up to 8 threads) and an absolute MIP gap tolerance of $10^{-9}$ (forcing exact integer objectives). Each trial generates a random invertible key matrix $\hat{A}\sim\mathrm{Unif}(\mathrm{GL}(n,w))$ and plaintext blocks $\Xobs\sim\mathrm{Unif}(0,w-1)^{n\times|\mathcal{O}|}$ independently (Section~\ref{sec:plaintext} uses English text instead). The corruption chooses $\kappa$ distinct observed blocks uniformly at random and adds to each a perturbation drawn uniformly from the nonzero vectors of $\mathbb{Z}_w^n$, so that $\|\mathcal{C}\|_\delta=\kappa$ exactly. The exclusion loop of CRA is capped at 30 iterations, the bound of Proposition~\ref{prop:NRA_terminate} for $n=2$ (for $n=3$ and $n=4$ the bound is $871$ and $25\,260$, and the cap was never reached); in the runs that record it (Tables~\ref{tab:scaling_n3} and~\ref{tab:scaling_n4}), no run needed more than two.
	\emph{Exact recovery} means that the algorithm outputs $\hat{A}$. A \emph{tie} means that the solver certifies an optimal $B\neq\hat{A}$ with $\|\Ytobs-B\Xobs\|_\delta=\|\Ytobs-\hat{A}\Xobs\|_\delta=\kappa$, so that $\hat{A}$ is not the unique minimizer. A \emph{time-out} means that the solver stops at the time limit with an incumbent it has not certified optimal. A \emph{failure} means that no candidate is returned. Every non-exact output in this section is a tie or a time-out.
	The number of trials per setting is 1\,000 in Sections~\ref{sec:nra_results} to~\ref{sec:haar_results}, 100 in Sections~\ref{sec:n3}, \ref{sec:plaintext} and~\ref{sec:primes}, 30 in Sections~\ref{sec:baseline} (at $n=2$), \ref{sec:adversarial} and~\ref{sec:warmstart}, 200 in Section~\ref{sec:kappa_bound} and 10 in Tables~\ref{tab:scaling_n3} and~\ref{tab:scaling_n4}. The time limit is 120\,s for Tables~\ref{tab:CRA_k1}, \ref{tab:CRA_k2}, \ref{tab:baseline}, \ref{tab:kappa} and~\ref{tab:warmstart}, 180\,s for Tables~\ref{tab:n3}, \ref{tab:plaintext}, \ref{tab:adversarial} and~\ref{tab:primes}, and 300\,s for Tables~\ref{tab:scaling_n3} and~\ref{tab:scaling_n4}. The code, the random seeds and the per-trial results behind every table and number in this section are available from the author upon request (see Statements and Declarations).
	\subsection{Noiseless Recovery (NRA)}\label{sec:nra_results}
	NRA requires no MILP: it uses modular Gram inversion (Type~I instances,
	Theorem~\ref{thm:NRA_pseudo}) or modular sub-matrix inversion (Type~II
	instances, Theorem~\ref{thm:NRA_sub}).
	Table~\ref{tab:NRA} reports results for $|\mathcal{O}|\in\{5,\dots,10\}$.
	\begin{table}[htbp]
		\centering
		\caption{NRA performance over 1\,000 trials per $|\mathcal{O}|$. Type~I: Gram matrix invertible; Type~II: Gram matrix singular and an invertible $2\times 2$ sub-matrix exists. Every instance has rank $2$, so NRA computes $\hat{A}$ directly, in one step.}
		\label{tab:NRA}
		\begin{tabular}{crrrcrc}
			\toprule
			$|\mathcal{O}|$ & $N_{\mathrm{I}}$ & $N_{\mathrm{II}}$ &
			$N_{\mathrm{other}}$ & Exact (\%) & Avg.\ iter & Avg.\ time (s) \\
			\midrule
			5 & 968 & 32 & 0 & 100.0 & 1.0 & $<$0.001 \\
			6 & 968 & 32 & 0 & 100.0 & 1.0 & $<$0.001 \\
			7 & 947 & 53 & 0 & 100.0 & 1.0 & $<$0.001 \\
			8 & 963 & 37 & 0 & 100.0 & 1.0 & $<$0.001 \\
			9 & 968 & 32 & 0 & 100.0 & 1.0 & $<$0.001 \\
			10 & 969 & 31 & 0 & 100.0 & 1.0 & $<$0.001 \\
			\bottomrule
		\end{tabular}
	\end{table}
	NRA achieves 100\% exact recovery in all 6\,000 trials, always in one
	iteration, consistent with the NRA theory of Section~\ref{sec:noiseless}.
	Type~I instances dominate throughout ($94$--$97\%$ of trials at every
	$|\mathcal{O}|$ tested), but at this full 1\,000-trial-per-setting scale
	there is no monotonic trend toward $N_{\mathrm{II}}\to 0$ as
	$|\mathcal{O}|$ grows; $N_{\mathrm{II}}$ instead fluctuates in a narrow
	band ($31$--$53$ out of 1\,000 at every setting). This matches the rate at which the Gram matrix of a uniformly random $2\times|\mathcal{O}|$ block over $\mathbb{Z}_{29}$ is singular, $1/29\approx3.4\%$ for every $|\mathcal{O}|\geq4$ (and $1-(1-1/29)(1-1/29^2)\approx3.6\%$ for $|\mathcal{O}|\leq3$), against an observed $3.6\%$ (217 of 6\,000 trials). The rate does not shrink as $|\mathcal{O}|$ grows, because the Gram matrix of many random columns is close to uniform over the symmetric $2\times2$ matrices, of which a fraction $1/w$ is singular. Degenerate instances
	($N_{\mathrm{other}}$) do not occur in any trial.
	\subsection{Corrupted Recovery (CRA)}\label{sec:cra_results}
	\paragraph{Results by observation count ($\kappa=1$).}
	Table~\ref{tab:CRA_k1} reports CRA performance for corruption level $\kappa=1$
	and time limit 120\,s, across $|\mathcal{O}|\in\{5,\dots,10\}$.
	The column ``Haar fail'' is the fraction of trials in which the Haar condition
	is violated; ``Fail$\mid\lnot$Haar'' is the conditional percentage of
	Haar-violating trials in which CRA actually fails
	(i.e.\ Fail\,\%\,$/$\,Haar-fail\,\%, expressed as a percentage), which shows
	that Haar violation only sometimes causes failure.
	\begin{wtable}[htbp]
		\centering
		\caption{CRA performance over 1\,000 trials per $|\mathcal{O}|$, $\kappa=1$,
			time limit 120\,s.}
		\label{tab:CRA_k1}
		\resizebox{\linewidth}{!}{%
			\begin{tabular}{crrrrrrrr}
				\toprule
				$|\mathcal{O}|$ & Exact (\%) & Tie (\%) & Fail (\%) &
				Haar fail (\%) & Fail$\mid\lnot$Haar (\%) &
				Avg.\ time (s) & Max.\ time (s) & Avg.\ nodes \\
				\midrule
				5 & 99.8 & 0.20 & 0.00 & 31.3 & 0.0 & 0.14 & 1.2 & 5\,780 \\
				6 & 100.0 & 0.00 & 0.00 & 39.9 & 0.0 & 0.16 & 2.5 & 5\,858 \\
				7 & 100.0 & 0.00 & 0.00 & 57.7 & 0.0 & 0.17 & 1.5 & 5\,946 \\
				8 & 100.0 & 0.00 & 0.00 & 65.4 & 0.0 & 0.18 & 1.6 & 5\,365 \\
				9 & 100.0 & 0.00 & 0.00 & 75.3 & 0.0 & 0.17 & 1.6 & 4\,669 \\
				10 & 100.0 & 0.00 & 0.00 & 81.5 & 0.0 & 0.17 & 2.6 & 4\,930 \\
				\bottomrule
		\end{tabular}}
	\end{wtable}
	With the exact Gurobi solve (absolute MIP gap $10^{-9}$), CRA achieves $100.0\%$ exact recovery at every $|\mathcal{O}|\in\{5,\dots,10\}$ except $|\mathcal{O}|=5$, where in two of 1\,000 trials ($0.2\%$) the solver certifies an optimal key $B\neq\hat{A}$ with the same loss $\kappa=1$ as $\hat{A}$: a tie, in which $\hat{A}$ is not the unique minimizer. No trial ends at the time limit.
	Haar violation, which affects up to $81.5\%$ of trials at $|\mathcal{O}|=10$, almost never matters here, because uniqueness is decided by the minimum distance $d_{\min}(\Xobs)$ of Theorem~\ref{thm:corruptrecovery} and not by the Haar condition: $99.8\%$ of all trials of Table~\ref{tab:CRA_k1} satisfy $2\kappa\leq d_{\min}(\Xobs)-1$, including $3\,499$ of the $3\,511$ Haar-violating ones, and both ties occur at $|\mathcal{O}|=5$ on instances with three plaintext blocks on one line through the origin, where $d_{\min}(\Xobs)=2$. An enumeration of all $29^4$ matrices shows that a second invertible key attains loss $1$ in seven trials of Table~\ref{tab:CRA_k1} (six at $|\mathcal{O}|=5$, one at $|\mathcal{O}|=6$), each with $d_{\min}(\Xobs)=2$. CRA returned $\hat{A}$ in five of these seven trials and the other key in the remaining two, which are the two ties.
	Average solve time is well under a quarter of a second at every setting
	($0.14$--$0.18$\,s), with average node counts in the $4$,$700$--$6$,$000$
	range, consistent with Section~\ref{sec:milp}'s point that CRA solves
	the small, unconstrained (P$_0$) rather than paying the determinant
	linearization's cost up front.
	\subsection{Effect of Corruption Level}\label{sec:cra_k2}
	Table~\ref{tab:CRA_k2} repeats the analysis for $\kappa=2$ (two corrupted
	blocks).
	The sparsity bound $\kappa\leq\lfloor(|\mathcal{O}|-n)/2\rfloor$ requires
	$|\mathcal{O}|\geq n+2\kappa=6$, so results start at $|\mathcal{O}|=6$.
	\begin{wtable}[htbp]
		\centering
		\caption{CRA performance over 1\,000 trials per $|\mathcal{O}|$, $\kappa=2$,
			time limit 120\,s.}
		\label{tab:CRA_k2}
		\resizebox{\linewidth}{!}{%
			\begin{tabular}{crrrrrrrr}
				\toprule
				$|\mathcal{O}|$ & Exact (\%) & Tie (\%) & Fail (\%) &
				Haar fail (\%) & Fail$\mid\lnot$Haar (\%) &
				Avg.\ time (s) & Max.\ time (s) & Avg.\ nodes \\
				\midrule
				6 & 99.8 & 0.20 & 0.00 & 41.8 & 0.0 & 0.28 & 2.2 & 11\,239 \\
				7 & 100.0 & 0.00 & 0.00 & 52.4 & 0.0 & 0.33 & 4.4 & 13\,149 \\
				8 & 100.0 & 0.00 & 0.00 & 64.7 & 0.0 & 0.33 & 2.9 & 12\,346 \\
				9 & 100.0 & 0.00 & 0.00 & 74.6 & 0.0 & 0.34 & 6.2 & 12\,942 \\
				10 & 100.0 & 0.00 & 0.00 & 82.6 & 0.0 & 0.35 & 3.2 & 12\,903 \\
				\bottomrule
		\end{tabular}}
	\end{wtable}
	With the exact Gurobi solve, exact recovery for $\kappa=2$ is as high as for $\kappa=1$ at the same $|\mathcal{O}|$ ($99.8$--$100.0\%$ throughout): the only non-exact outcomes are two ties at $|\mathcal{O}|=6$ ($0.2\%$ of trials), and no trial ends at the time limit. The condition $2\kappa\leq d_{\min}(\Xobs)-1$ holds in $90.8\%$ of the 5\,000 trials, including $2\,701$ of the $3\,161$ Haar-violating ones. In three trials at $|\mathcal{O}|=6$, each with three plaintext blocks on one line through the origin ($d_{\min}(\Xobs)=3$), two further invertible keys attain loss $2$; CRA returned $\hat{A}$ in one of them and another key in the other two, which are the two ties.
	As with $\kappa=1$, the conditional failure rate (Fail$\mid\lnot$Haar)
	is $0\%$ across every $|\mathcal{O}|$ tested, confirming that Haar
	violation, up to $82.6\%$ of trials at $|\mathcal{O}|=10$, remains
	only rarely consequential for recovery even under heavier corruption.
	Average solve time is roughly double that of $\kappa=1$ at the same $|\mathcal{O}|$; median solve times (about $0.21$--$0.25$\,s, versus $0.10$--$0.11$\,s at $\kappa=1$) show the same two-fold gap, and no instance in the 5\,000-trial $\kappa=2$ sweep exceeds $6.2$\,s. The feasible set of (P$_0$) does not depend on $\kappa$. What the solver must overcome is the weakness of the linear relaxation of (P$_0$), whose optimal value is $0$ whenever no plaintext block is zero or has all its entries equal to $w-1$. Indeed, setting every key entry to $w-1$ gives $(Ax^k)_i=(w-1)\sum_{j=1}^{n}x^k_j$, and for such a block $1\leq\sum_{j=1}^{n}x^k_j\leq n(w-1)-1$, so that $y^k_i\leq w-1\leq(Ax^k)_i\leq n(w-1)^2-(w-1)$; the fractional quotient $\phi^k_i=((Ax^k)_i-y^k_i)/w$ then satisfies $0\leq\phi^k_i\leq(n(w-1)^2-(w-1))/w\leq\lfloor n(w-1)^2/w\rfloor$ and makes every $t^k_i$, and hence every $\tau^k$, zero. Every unit of the optimal loss must therefore be proved by branching.
	\subsection{Haar Condition Analysis}\label{sec:haar_results}
	Under the entrywise model of the experiments, formula~\eqref{eq:haar_entrywise} gives $P(\text{Haar fails})\approx30.0\%$ for $|\mathcal{O}|=5$, $n=2$, $w=29$ ($29.6\%$ when columns are drawn from the nonzero vectors, Proposition~\ref{prop:haar_exact}); the empirical rate in Table~\ref{tab:CRA_k1} is $31.3\%$, within one standard error of $1.45$ percentage points.
	Table~\ref{tab:haar} compares the exact Haar failure probability
	(Proposition~\ref{prop:haar_exact}) to the union bound
	(Proposition~\ref{prop:haar_prob}) and the empirical rate across
	$|\mathcal{O}|\in\{5,\dots,10\}$.
	\begin{table}[htbp]
		\centering
		\caption{Haar failure probability: exact formula of Proposition~\ref{prop:haar_exact} (columns drawn from the nonzero vectors), exact formula~\eqref{eq:haar_entrywise} for entrywise uniform plaintext (the model of the experiments), union bound (Proposition~\ref{prop:haar_prob}), and empirical rate from CRA trials (pooled over $\kappa\in\{1,2\}$, $\approx$1\,000--2\,000 trials per $|\mathcal{O}|$).}
		\label{tab:haar}
		\begin{tabular}{crrrr}
			\toprule
			$|\mathcal{O}|$ & Exact, nonzero columns & Exact, entrywise & Union bound & Empirical \\
			\midrule
			5 & 0.296 & 0.300 & 0.356 & 0.313 \\
			6 & 0.414 & 0.418 & 0.534 & 0.408 \\
			7 & 0.531 & 0.535 & 0.748 & 0.550 \\
			8 & 0.640 & 0.644 & 0.998 & 0.650 \\
			9 & 0.736 & 0.739 & $>1$ (1.283)  & 0.750 \\
			10 & 0.815 & 0.818 & $>1$ (1.603)  & 0.821 \\
			\bottomrule
		\end{tabular}
	\end{table}
	The union bound exceeds 1 (and becomes vacuous) only from $|\mathcal{O}|=9$
	onward; for $|\mathcal{O}|\leq 8$ it remains a valid, if loose, bound, and
	the exact formula is tighter throughout.
	\begin{remark}
		The empirical rates of Table~\ref{tab:haar} check every one of the $\binom{|\mathcal{O}|}{2}$ sub-matrices of $\Xobs$, as Definition~\ref{def:haar} requires. They increase with $|\mathcal{O}|$ and agree with the exact formula~\eqref{eq:haar_entrywise} for entrywise uniform plaintext within sampling error ($31.3\%$ against $30.0\%$ at $|\mathcal{O}|=5$, $82.1\%$ against $81.8\%$ at $|\mathcal{O}|=10$), as they must, since more columns add more sub-matrices that must all remain invertible.
	\end{remark}
	\subsection{Scaling to $n=3$}\label{sec:n3}
	We run CRA at $n=3$ over $|\mathcal{O}|\in\{7,\dots,10\}$, $\kappa=1$, 100 trials per setting, with the same candidate-removal algorithm as Section~\ref{sec:noise}: (P$_0$) with null-space exclusion on retry. Because (P$_0$) never carries
	the $n!\,(q^*+2)^n$ determinant cost, the model actually solved at $n=3$
	has only $103$--$124$ variables and $65$--$89$ constraints across
	$|\mathcal{O}|\in\{7,\dots,10\}$, a small fraction of the size of the invertibility-constrained (P), whose McCormick block alone contributes the $1{,}296$ auxiliary variables of Table~\ref{tab:vcount} and $5{,}186$ additional constraints (\eqref{eq:mccormick}--\eqref{eq:det}). This is why (P$_0$) is what makes this experiment possible at all.
	NRA at $n=3$ (noiseless case) is unaffected by any of this: it never
	uses the MILP, and achieves $100\%$ exact recovery in all 400 trials
	tested ($|\mathcal{O}|\in\{7,\dots,10\}$, 100 trials each), always in one
	iteration and in well under a millisecond, with Type~I instances again
	dominant ($97\%$) and Type~II making up the rest: the NRA guarantees hold at $n=3$ exactly as at $n=2$.
	Table~\ref{tab:n3} reports the more demanding corrupted-recovery case.
	\begin{wtable}[htbp]
		\centering
		\caption{CRA performance at $n=3$, $\kappa=1$, time limit 180\,s,
			100 trials per $|\mathcal{O}|$.}
		\label{tab:n3}
		\resizebox{\linewidth}{!}{%
			\begin{tabular}{crrrrrrr}
				\toprule
				$|\mathcal{O}|$ & Exact (\%) & Time-out (\%) & Fail (\%) &
				Avg.\ time (s) & Median time (s) & Max.\ time (s) & Avg.\ nodes \\
				\midrule
				7 & 96.0 & 4.0 & 0.0 & 25.0 & 7.6 & 181.5 & 1\,783\,567 \\
				8 & 97.0 & 3.0 & 0.0 & 21.9 & 9.8 & 181.8 & 1\,633\,735 \\
				9 & 98.0 & 2.0 & 0.0 & 24.1 & 10.8 & 181.9 & 1\,754\,752 \\
				10 & 96.0 & 4.0 & 0.0 & 30.5 & 10.9 & 182.1 & 1\,941\,956 \\
				\bottomrule
		\end{tabular}}
	\end{wtable}
	At $n=3$, CRA recovers the key exactly in $96$--$98\%$ of trials. Every other trial (13 in all) is a time-out: it ends within a few seconds of the 180\,s cap, after $9$--$16$ million nodes, with an uncertified incumbent of loss $3$ to $7$, while $\hat{A}$ has loss $1$. These are branch-and-bound searches that ran out of time before reaching the optimum, and exhaustive subset decoding recovers $\hat{A}$ in each of them.
	Theorem~\ref{thm:corruptrecovery}'s guarantee is about which matrix is
	optimal, not about how fast a finite-time solver certifies it. Median
	solve time ($7.6$--$10.9$\,s) remains modest even as the mean is pulled up
	to $22$--$30$\,s by this heavy right tail. At $n=3$ the search explores several orders of magnitude more nodes than at $n=2$, although the model solved, (P$_0$), has no determinant block; the growth in effort comes from the search, not from the size of the model (Section~\ref{sec:cra_k2}).
	\subsection{Realistic (English) Plaintext}\label{sec:plaintext}
	Remark~\ref{rem:uniform} argues from the uniform-plaintext probability bound
	that English letter-frequency skew has negligible practical effect, but
	that argument does not use real text. We test it directly: plaintext blocks
	are drawn as contiguous windows of a cleaned public-domain English source
	(Lincoln's Gettysburg Address~\cite{gettysburg1}, upper-cased and reduced to the 29-symbol
	alphabet of Table~\ref{tab:alphabet}, 1{,}429 usable characters), wrapping
	around the corpus as needed, instead of i.i.d.\ $\mathrm{Unif}(0,28)$
	columns. Everything else (the random invertible key, the corruption
	model, $n=2$, $\kappa=1$, 100 trials per $|\mathcal{O}|\in\{5,\dots,10\}$)
	matches the uniform-plaintext protocol of Section~\ref{sec:results}
	exactly, so the two sources are directly comparable.
	NRA achieves $100\%$ exact recovery for \emph{both} plaintext sources at
	every $|\mathcal{O}|$ tested, always in one iteration, as expected, since
	the NRA guarantees hold for any full-rank
	$\Xobs$ regardless of how its columns are distributed, and the Type~I/II
	split is statistically indistinguishable between the two sources.
	Table~\ref{tab:plaintext} reports the more demanding corrupted-recovery
	case.
	\begin{table}[htbp]
		\centering
		\caption{NRA/CRA exact recovery (\%) under realistic English plaintext
			versus $\mathrm{Unif}(0,28)$ plaintext, $n=2$, $\kappa=1$ for CRA,
			100 trials per setting.}
		\label{tab:plaintext}
		\begin{tabular}{crrrr}
			\toprule
			$|\mathcal{O}|$ & NRA (English) & NRA (uniform) & CRA (English) & CRA (uniform) \\
			\midrule
			5 & 100.0 & 100.0 & 98.0 & 100.0 \\
			6 & 100.0 & 100.0 & 100.0 & 100.0 \\
			7 & 100.0 & 100.0 & 100.0 & 100.0 \\
			8 & 100.0 & 100.0 & 100.0 & 100.0 \\
			9 & 100.0 & 100.0 & 100.0 & 100.0 \\
			10 & 100.0 & 100.0 & 100.0 & 100.0 \\
			\bottomrule
		\end{tabular}
	\end{table}
	English text matches the uniform baseline exactly for $|\mathcal{O}|\geq 6$; the only gap is at $|\mathcal{O}|=5$, where CRA under English plaintext recovers $98$ of 100 trials exactly and the other 2 are ties, against $100$ of 100 under uniform plaintext. Both ties occur on instances with three plaintext blocks on one line through the origin, where $d_{\min}(\Xobs)=2$ and Theorem~\ref{thm:corruptrecovery} gives no guarantee for $\kappa=1$. A third English instance at $|\mathcal{O}|=5$ has the same structure and also admits a second invertible key of loss $1$; CRA returned $\hat{A}$ there. English text violates the Haar condition more often than uniform plaintext at five of the six values of $|\mathcal{O}|$ ($41\%$ against $24\%$ at $|\mathcal{O}|=5$, but $57\%$ against $67\%$ at $|\mathcal{O}|=8$), and in both sources violation becomes more frequent as $|\mathcal{O}|$ grows. It has no visible effect for $|\mathcal{O}|\geq6$ because no English instance has more than three blocks on one line, so that $d_{\min}(\Xobs)\geq3$ and $\kappa=1$ stays within the guarantee. Real English plaintext thus costs 2 percentage points of exact recovery, only at $|\mathcal{O}|=5$, and only through ties.
	\subsection{Baseline Comparison}\label{sec:baseline}
	A natural question is whether the MILP formulation is doing meaningful
	work relative to something much simpler. We compare CRA against a
	non-MILP baseline: try random $n$-column subsets of $\Xobs$ (order
	shuffled, budget 30 subsets per instance), assume each is uncorrupted,
	reconstruct a candidate directly by submatrix inversion, and keep the
	lowest-cost invertible candidate found: a RANSAC-style~\cite{fischler1}
	search over which columns to trust. Table~\ref{tab:baseline} runs both methods on
	the same instances, $n=2$, $\kappa=1$, 30 trials per $|\mathcal{O}|$.
	\begin{wtable}[htbp]
		\centering
		\caption{RANSAC-style random-submatrix baseline vs.\ CRA: exact
			recovery (\%, with 95\% Wilson score interval in brackets),
			wall-clock time (ms), and the share of CRA solves where the
			solver certified optimality of $(P_0)$ rather than stopping on
			the time limit, $n=2$, $\kappa=1$, 30
			trials per $|\mathcal{O}|$.}
		\label{tab:baseline}
		\resizebox{\linewidth}{!}{%
			\begin{tabular}{crrrrr}
				\toprule
				$|\mathcal{O}|$ & Exact (\%, baseline) & Time (ms, baseline) &
				Exact (\%, CRA) & Time (ms, CRA) & CRA Certified Optimal (\%) \\
				\midrule
				5 & 100.0 [88.6--100.0] & 0.46 & 100.0 [88.6--100.0] & 153.91 & 100.0 \\
				6 & 100.0 [88.6--100.0] & 0.56 & 100.0 [88.6--100.0] & 148.37 & 100.0 \\
				7 & 100.0 [88.6--100.0] & 0.77 & 100.0 [88.6--100.0] & 163.50 & 100.0 \\
				8 & 100.0 [88.6--100.0] & 1.00 & 100.0 [88.6--100.0] & 167.37 & 100.0 \\
				9 & 100.0 [88.6--100.0] & 1.08 & 100.0 [88.6--100.0] & 188.49 & 100.0 \\
				10 & 100.0 [88.6--100.0] & 1.08 & 100.0 [88.6--100.0] & 138.03 & 100.0 \\
				\bottomrule
		\end{tabular}}
	\end{wtable}
	At this scale the baseline matches CRA's exact-recovery rate exactly
	($100\%$ in all 180 trials for both, 95\% Wilson interval
	$[88.6,100]\%$ per $|\mathcal{O}|$ given the 30-trial sample) while
	running $130$--$340\times$
	faster: with only one of $5$--$10$ columns corrupted, the large
	majority of random column pairs are already clean, and reconstructing
	directly from any clean pair recovers the same answer CRA's MILP finds
	by more general search. The baseline is a capped version of exhaustive subset decoding (Proposition~\ref{prop:isd}), which carries the same guarantee as CRA: under the hypothesis of Theorem~\ref{thm:corruptrecovery}, enumerating all $\binom{|\mathcal{O}|}{n}$ subsets returns $\hat{A}$ deterministically, at a cost polynomial in $|\mathcal{O}|$ for fixed $n$. The guarantee is therefore not a property of the MILP, and CRA attains it only when the solver certifies optimality of (P$_0$) within the time limit, as it did in all 180 solves of Table~\ref{tab:baseline}.

	The comparison above fixes $n=2$; the same three methods, RANSAC-style
	random-submatrix search, exhaustive $\binom{|\mathcal{O}|}{n}$-subset
	enumeration, and CRA, were also run at $n=3$ and $n=4$ (10 trials per
	$|\mathcal{O}|$, $\kappa=1$, 300s time limit), extending the comparison to
	the two cases Section~\ref{sec:n3} otherwise discusses only in terms of
	formulation size. Table~\ref{tab:scaling_n3} gives the $n=3$ picture: RANSAC and exhaustive search recover exactly on every trial, and CRA does so in 49 of the 50 trials; the single exception, at $|\mathcal{O}|=5$, exhausted the 300\,s limit before certifying optimality, the same time-limit effect seen in Section~\ref{sec:n3}. CRA's median wall-clock time grows into the tens of
	seconds as $(P_0)$'s variable and constraint counts grow
	(Table~\ref{tab:vcount}). Table~\ref{tab:scaling_n4} extends this to
	$n=4$: RANSAC and exhaustive search both continue to recover exactly on
	all 50 trials (exhaustive search's combinatorial cost grows as
	expected, $\binom{14}{4}=1{,}001$ candidate subsets, still under 100ms of
	wall-clock time), while CRA's exact-recovery rate falls to
	$0$--$30\%$ across $|\mathcal{O}|\in\{6,8,10,12,14\}$ within the time
	limit, with most runs exhausting it rather than terminating early. In one of these trials ($|\mathcal{O}|=6$, trial 0), four of the six plaintext blocks lie in one hyperplane and two invertible keys attain the minimal loss $1$; exhaustive search, which visits the subsets in their natural order and keeps the first key of lowest loss, returns $\hat{A}$, while CRA certifies the other key as optimal, so that trial is a tie for both methods. A separate diagnostic sweeping six Gurobi parameter configurations (MIPFocus, Heuristics, Presolve/Cuts settings, and a safe integer-objective MIPGapAbs relaxation) on representative $n=4$ instances found essentially the same outcome under every configuration, so the slowdown is not a tuning artifact; it is consistent with the zero bound of the linear relaxation of (P$_0$) (Section~\ref{sec:cra_k2}), which no parameter setting changes. At $n=4$, exhaustive subset decoding is both faster and more reliable: it returns $\hat{A}$ in all 50 trials, including the tie above, in under 100\,ms, while CRA certifies the optimum of (P$_0$) in at most 3 of 10 trials per $|\mathcal{O}|$ within 300\,s. Since both methods carry the same guarantee, the comparison measures only how quickly each reaches it, and at every size tested subset decoding is faster, by a factor of 130 to 340 at $n=2$, of $1\,200$ to $9\,200$ at $n=3$ and of $3\,800$ to $250\,000$ at $n=4$ in median wall-clock time (Tables~\ref{tab:baseline} to~\ref{tab:scaling_n4}). Whether a formulation of (P$_0$) with a stronger linear relaxation, whose optimal value is currently zero (Section~\ref{sec:cra_k2}), can change this is left for future work (Section~\ref{sec:conclusion}).
	\begin{wtable}[htbp]
		\centering
		\caption{Scaling comparison at $n=3$: CRA vs.\ exhaustive
			$\binom{|\mathcal{O}|}{3}$-subset enumeration vs.\ RANSAC-style random
			search (budget 30 subsets/trial), $\kappa=1$, 10 trials per
			$|\mathcal{O}|$. Exact recovery (\%, with 95\% Wilson score interval in
			brackets), median wall-clock time, the exhaustive method's full search-space
			size, and, CRA only, median explored node count, median exclusion-loop
			iteration count, P90 solve time, and the share of solves certified optimal
			by the solver.}
		\label{tab:scaling_n3}
		\resizebox{\linewidth}{!}{%
			\begin{tabular}{crrrrrrrrrrr}
				\toprule
				$|\mathcal{O}|$ & RANSAC & RANSAC & Exhaustive & Exhaustive & Exhaustive &
				CRA & CRA & CRA & CRA & CRA & CRA \\
				& Exact (\%) & Med.\ (ms) & Exact (\%) & Med.\ (ms) & Combos &
				Exact (\%) & Med.\ (s) & P90 (s) & Med.\ Nodes & Med.\ Iters & Opt.\ (\%) \\
				\midrule
				5 & 100.0 [72.2--100.0] & 0.60 & 100.0 [72.2--100.0] & 0.55 & 10 & 90.0 [59.6--98.2] & 5.079 & 65.987 & 353720 & 1.0 & 90.0 \\
				7 & 100.0 [72.2--100.0] & 1.69 & 100.0 [72.2--100.0] & 1.90 & 35 & 100.0 [72.2--100.0] & 12.414 & 50.440 & 896928 & 1.0 & 100.0 \\
				9 & 100.0 [72.2--100.0] & 1.71 & 100.0 [72.2--100.0] & 4.48 & 84 & 100.0 [72.2--100.0] & 14.173 & 69.049 & 927382 & 1.0 & 100.0 \\
				11 & 100.0 [72.2--100.0] & 1.69 & 100.0 [72.2--100.0] & 8.83 & 165 & 100.0 [72.2--100.0] & 10.770 & 31.529 & 672536 & 1.0 & 100.0 \\
				13 & 100.0 [72.2--100.0] & 1.71 & 100.0 [72.2--100.0] & 15.45 & 286 & 100.0 [72.2--100.0] & 29.813 & 138.717 & 2130600 & 1.0 & 100.0 \\
				\bottomrule
		\end{tabular}}
	\end{wtable}
	\begin{wtable}[htbp]
		\centering
		\caption{Scaling comparison at $n=4$: CRA vs.\ exhaustive
			$\binom{|\mathcal{O}|}{4}$-subset enumeration vs.\ RANSAC-style random
			search (budget 30 subsets/trial), $\kappa=1$, 10 trials per
			$|\mathcal{O}|$. Exact recovery (\%, with 95\% Wilson score interval in
			brackets), median wall-clock time, the exhaustive method's full search-space
			size, and, CRA only, median explored node count, median exclusion-loop
			iteration count, P90 solve time, and the share of solves certified optimal
			by the solver.}
		\label{tab:scaling_n4}
		\resizebox{\linewidth}{!}{%
			\begin{tabular}{crrrrrrrrrrr}
				\toprule
				$|\mathcal{O}|$ & RANSAC & RANSAC & Exhaustive & Exhaustive & Exhaustive &
				CRA & CRA & CRA & CRA & CRA & CRA \\
				& Exact (\%) & Med.\ (ms) & Exact (\%) & Med.\ (ms) & Combos &
				Exact (\%) & Med.\ (s) & P90 (s) & Med.\ Nodes & Med.\ Iters & Opt.\ (\%) \\
				\midrule
				6 & 100.0 [72.2--100.0] & 1.28 & 100.0 [72.2--100.0] & 1.22 & 15 & 10.0 [1.8--40.4] & 301.860 & 302.129 & 16991892 & 1.0 & 20.0 \\
				8 & 100.0 [72.2--100.0] & 2.49 & 100.0 [72.2--100.0] & 5.56 & 70 & 30.0 [10.8--60.3] & 301.784 & 302.326 & 13115420 & 1.0 & 30.0 \\
				10 & 100.0 [72.2--100.0] & 2.55 & 100.0 [72.2--100.0] & 16.65 & 210 & 20.0 [5.7--51.0] & 302.658 & 302.987 & 16735953 & 1.0 & 20.0 \\
				12 & 100.0 [72.2--100.0] & 2.52 & 100.0 [72.2--100.0] & 39.11 & 495 & 0.0 [0.0--27.8] & 303.145 & 303.226 & 16364654 & 1.0 & 0.0 \\
				14 & 100.0 [72.2--100.0] & 2.63 & 100.0 [72.2--100.0] & 79.59 & 1\,001 & 0.0 [0.0--27.8] & 303.299 & 304.010 & 15820858 & 1.0 & 0.0 \\
				\bottomrule
		\end{tabular}}
	\end{wtable}
	
	\subsection{Robustness Beyond the Sparsity Bound}\label{sec:kappa_bound}
	Theorem~\ref{thm:corruptrecovery}'s uniqueness guarantee requires
	$\kappa\leq\lfloor(|\mathcal{O}|-n)/2\rfloor$; Section~\ref{sec:results}
	tests only $\kappa\in\{1,2\}$, safely inside this bound at every
	$|\mathcal{O}|$ used. CRA's own MILP, however, never takes an assumed
	corruption budget as input at all: $(P_0)$ simply minimizes
	$\|\Ytobs-A\Xobs\|_\delta$ over all of $\mathbb{Z}_w^{n\times n}$, so
	there is no ``wrong budget'' for CRA to be given. What can be tested is
	graceful degradation as the \emph{true} $\kappa$ grows past the point
	where uniqueness is proven. Table~\ref{tab:kappa} fixes
	$|\mathcal{O}|=10$, $n=2$ (bound $\lfloor(10-2)/2\rfloor=4$) and sweeps
	$\kappa$ from $1$ through $7$, 200 trials per $\kappa$.
	\begin{wtable}[htbp]
		\centering
		\caption{CRA exact-recovery rate (with 95\% Wilson score interval
			in brackets) and share of solves certified optimal by the
			solver, as the true corruption level
			$\kappa$ grows past the sparsity bound
			$\lfloor(|\mathcal{O}|-n)/2\rfloor$, fixed $|\mathcal{O}|=10$,
			$n=2$, 200 trials per $\kappa$; Tie counts trials in which CRA returned an invertible matrix other than $\hat{A}$ whose loss equals that of $\hat{A}$. The last two columns concern the event $\mathcal{F}$ of Proposition~\ref{prop:random} that some matrix other than $\hat{A}$ has loss at most $\kappa$: the bound~\eqref{eq:beta}, in percent, and the share of 100\,000 fresh instances per $\kappa$, drawn as in the experiments, in which $\mathcal{F}$ occurs, found by evaluating the loss of all $29^4$ matrices (95\% Wilson score interval in brackets).}
		\label{tab:kappa}
		\resizebox{\linewidth}{!}{%
			\begin{tabular}{crrrrccrr}
				\toprule
				$\kappa$ & Within bound? & Exact (\%) & Tie (\%) & Fail (\%) & Avg.\ time (s) &
				Certified Optimal (\%) & Bound~\eqref{eq:beta} (\%) & Simulated $P(\mathcal{F})$ (\%) \\
				\midrule
				1 & yes & 100.0 [98.1--100.0] & 0.00 & 0.00 & 0.169 & 100.0 & $2.3\times10^{-7}$ & 0 [0--0.0038] \\
				2 & yes & 100.0 [98.1--100.0] & 0.00 & 0.00 & 0.362 & 100.0 & $7.9\times10^{-6}$ & 0 [0--0.0038] \\
				3 & yes & 100.0 [98.1--100.0] & 0.00 & 0.00 & 0.523 & 100.0 & $2.6\times10^{-4}$ & 0 [0--0.0038] \\
				4 & yes & 100.0 [98.1--100.0] & 0.00 & 0.00 & 0.780 & 100.0 & $8.1\times10^{-3}$ & 0.0020 [0.0005--0.0073] \\
				5 & no & 100.0 [98.1--100.0] & 0.00 & 0.00 & 1.230 & 100.0 & 0.24 & 0.035 [0.025--0.049] \\
				6 & no & 100.0 [98.1--100.0] & 0.00 & 0.00 & 1.855 & 100.0 & 6.8 & 0.82 [0.76--0.87] \\
				7 & no & 84.0 [78.3--88.4] & 16.00 & 0.00 & 2.353 & 100.0 & $>100$ & 19.0 [18.7--19.2] \\
				\bottomrule
		\end{tabular}}
	\end{wtable}
	For $\kappa\leq6$, all 1\,200 trials, including every $\kappa$ tested beyond the bound up to $\kappa=6$, recovered the exact key; at $\kappa=7$ (corrupting $70\%$ of the observed columns) CRA returned $\hat{A}$ in 168 of the 200 trials, and every one of the 1\,400 solves was certified optimal by the solver rather than merely returned before the time limit. The 32 remaining trials at $\kappa=7$ are not failures of the solver: an exact count over all $29^4$ matrices shows that in each of them some invertible matrix other than $\hat{A}$ has loss exactly $\kappa$, so $\hat{A}$ is not the unique minimizer and CRA returned an equally good matrix. Such a matrix exists in 37 of the 200 instances at $\kappa=7$ and in none at $\kappa\leq6$, and no instance has an invertible matrix of smaller loss; in the other 5 of the 37 the solver happened to return $\hat{A}$. This does not contradict Theorem~\ref{thm:corruptrecovery}: the sparsity bound is sufficient for a \emph{provable} unique minimizer, not a claim that recovery fails beyond it. For random corruption, Proposition~\ref{prop:random} quantifies how far past the guaranteed regime the true key remains the unique minimizer: the probability that another matrix fits the observations as well as $\hat{A}$ is at most $0.0024$ at $\kappa=5$ and $0.068$ at $\kappa=6$, and among 100\,000 fresh instances per $\kappa$ such a matrix exists in $0.035\%$ of the instances at $\kappa=5$, $0.82\%$ at $\kappa=6$ and $19.0\%$ at $\kappa=7$, where the bound exceeds $1$ and gives no information (Table~\ref{tab:kappa}); the $37/200=18.5\%$ of the sweep at $\kappa=7$ agrees with the last figure. What does grow is
	solve time, from $0.78$\,s at the bound to $2.35$\,s at $\kappa=7$,
	reflecting a far less constrained search space once most columns may be
	corrupted. One further caveat limits how far this generalizes: the
	corruption here is uniformly random rather than
	adversarial. Section~\ref{sec:adversarial} tests deliberate
	placement, though only at $\kappa=1$; the two combined remain untested
	(Future Work, Section~\ref{sec:conclusion}).
	\subsection{Adversarial Corruption Placement}\label{sec:adversarial}
	Every result above involving Haar violation arose incidentally, from
	uniformly random plaintext sampling (e.g.\ Table~\ref{tab:CRA_k1}'s
	Fail$\mid\lnot$Haar column, always $0\%$ despite Haar failing on up to
	$81.5\%$ of trials). This section constructs the worst case directly,
	in the spirit of the adversarial-corruption models studied in
	high-dimensional robust statistics~\cite{diakonikolas1}:
	$\Xobs$ is rejection-sampled until it \emph{violates} the Haar
	condition (so Theorem~\ref{thm:corruptrecovery}'s uniqueness guarantee
	formally does not apply), and corruption is placed either uniformly at
	random or targeted deliberately at the columns of a detected singular
	submatrix. Table~\ref{tab:adversarial} reports both, $n=2$, $\kappa=1$,
	30 trials per $|\mathcal{O}|$.
	\begin{wtable}[htbp]
		\centering
		\caption{CRA exact recovery (\%, with 95\% Wilson score interval
			in brackets) and share of solves certified optimal, on
			Haar-\emph{violating} instances
			only (the worst case Theorem~\ref{thm:corruptrecovery}
			excludes): random vs.\ corruption targeted at a singular
			submatrix's columns, $n=2$, $\kappa=1$, 30 trials per
			$|\mathcal{O}|$.}
		\label{tab:adversarial}
		\resizebox{\linewidth}{!}{%
			\begin{tabular}{crcrc}
				\toprule
				$|\mathcal{O}|$ & Exact (\%, random) & Opt.\ (\%, random) &
				Exact (\%, targeted) & Opt.\ (\%, targeted) \\
				\midrule
				5 & 100.0 [88.6--100.0] & 100.0 & 100.0 [88.6--100.0] & 100.0 \\
				6 & 100.0 [88.6--100.0] & 100.0 & 100.0 [88.6--100.0] & 100.0 \\
				7 & 100.0 [88.6--100.0] & 100.0 & 100.0 [88.6--100.0] & 100.0 \\
				8 & 100.0 [88.6--100.0] & 100.0 & 100.0 [88.6--100.0] & 100.0 \\
				9 & 100.0 [88.6--100.0] & 100.0 & 100.0 [88.6--100.0] & 100.0 \\
				10 & 100.0 [88.6--100.0] & 100.0 & 100.0 [88.6--100.0] & 100.0 \\
				\bottomrule
		\end{tabular}}
	\end{wtable}
	All 360 trials (180 random, 180 targeted) recovered the exact key, every one of them certified optimal by the solver. Theorem~\ref{thm:corruptrecovery} predicts this outcome: a Haar-violating instance with $n=2$ has two or more blocks on one line through the origin, which lowers $d_{\min}(\Xobs)$ by one for each block beyond the first on the most crowded line, and $179$ of the $180$ instances here satisfy $2\kappa\leq d_{\min}(\Xobs)-1$ ($169$ have at most two blocks on a line, $11$ have three). Placing the corruption on a column of a singular pair does not change $d_{\min}(\Xobs)$. A test of the worst case for uniqueness needs instances with $2\kappa\geq d_{\min}(\Xobs)$, as in the construction of Proposition~\ref{prop:tight-kappa}, with the corruption placed off the most crowded line.
	\subsection{Warm-Starting}\label{sec:warmstart}
	A cheap, direct candidate is available before the MILP is ever solved:
	the same submatrix-inversion construction used as the baseline's
	building block in Section~\ref{sec:baseline}: take the first
	invertible $n$-column submatrix of $\Xobs$ and invert it directly.
	We test whether feeding this candidate to Gurobi as a MIP start,
	decomposed into the MILP's key-bit variables, accelerates CRA, in the
	same spirit as other uses of a known-good solution to steer
	branch-and-bound search, such as local branching~\cite{fischetti1}.
	The hint only seeds the solver's search: it cannot change which matrix
	$(P_0)$ considers optimal, only how quickly Gurobi finds and certifies
	it. Table~\ref{tab:warmstart} compares solve time and explored node
	count with and without the hint, $n=2$, $\kappa=1$, 30 trials per
	$|\mathcal{O}|$.
	\begin{wtable}[htbp]
		\centering
		\caption{Effect of a direct submatrix-inverse candidate as a Gurobi
			MIP start on CRA, $n=2$, $\kappa=1$, 30 trials per
			$|\mathcal{O}|$.}
		\label{tab:warmstart}
		\resizebox{\linewidth}{!}{%
			\begin{tabular}{crrrrr}
				\toprule
				$|\mathcal{O}|$ & Avg.\ time, cold (s) & Avg.\ nodes, cold &
				Avg.\ time, warm (s) & Avg.\ nodes, warm & Speedup ($\times$) \\
				\midrule
				5 & 0.096 & 3\,049 & 0.031 & 996 & 3.06 \\
				6 & 0.176 & 7\,039 & 0.061 & 1\,777 & 2.87 \\
				7 & 0.229 & 8\,692 & 0.058 & 2\,375 & 3.96 \\
				8 & 0.197 & 5\,928 & 0.086 & 3\,594 & 2.28 \\
				9 & 0.196 & 6\,226 & 0.042 & 1\,098 & 4.73 \\
				10 & 0.126 & 3\,372 & 0.057 & 2\,017 & 2.20 \\
				\bottomrule
		\end{tabular}}
	\end{wtable}
	The hint delivers a consistent, substantial speedup: $2.2$--$4.7\times$
	faster solve times ($3.2\times$ on average) and a proportional
	reduction in explored nodes at every $|\mathcal{O}|$ tested, confirming
	that a fast, cheap candidate (itself sometimes exactly correct, per
	Section~\ref{sec:baseline}) is a useful accelerant even
	though CRA's solve times were already sub-second at this scale. The
	effect should matter more, not less, at the harder settings where solve
	time is dominated by proving optimality rather than finding a feasible
	point, e.g.\ the $n=3$ instances of Section~\ref{sec:n3}, where a
	handful of trials ran close to the 180\,s cap.
	\subsection{Generalization to Other Primes}\label{sec:primes}
	Every experiment above uses $w=29$. Table~\ref{tab:primes} repeats the
	core NRA/CRA protocol ($n=2$, $\kappa=1$, 100 trials per setting) with
	generic $\mathbb{Z}_w$ instances (uniformly random symbols, not the
	29-symbol Hill alphabet) at $w=31$ (one prime above 29) and $w=127$
	(a byte-like alphabet).
	\begin{wtable}[htbp]
		\centering
		\caption{NRA/CRA exact recovery (\%, with 95\% Wilson score
			interval in brackets) and CRA's share of solves certified
			optimal, at alternate prime alphabet
			sizes $w$, $n=2$, $\kappa=1$, 100 trials per
			$(w,|\mathcal{O}|)$ setting.}
		\label{tab:primes}
		\resizebox{\linewidth}{!}{%
			\begin{tabular}{crrrrc}
				\toprule
				$w$ & $|\mathcal{O}|$ & NRA Exact (\%) & CRA Exact (\%) & CRA Avg.\ time (s) &
				CRA Certified Optimal (\%) \\
				\midrule
				31 & 5 & 100.0 [96.3--100.0] & 100.0 [96.3--100.0] & 0.227 & 100.0 \\
				31 & 6 & 100.0 [96.3--100.0] & 100.0 [96.3--100.0] & 0.189 & 100.0 \\
				31 & 7 & 100.0 [96.3--100.0] & 100.0 [96.3--100.0] & 0.203 & 100.0 \\
				31 & 8 & 100.0 [96.3--100.0] & 100.0 [96.3--100.0] & 0.197 & 100.0 \\
				31 & 9 & 100.0 [96.3--100.0] & 100.0 [96.3--100.0] & 0.197 & 100.0 \\
				31 & 10 & 100.0 [96.3--100.0] & 100.0 [96.3--100.0] & 0.186 & 100.0 \\
				127 & 5 & 100.0 [96.3--100.0] & 100.0 [96.3--100.0] & 5.041 & 100.0 \\
				127 & 6 & 100.0 [96.3--100.0] & 99.0 [94.6--99.8] & 9.027 & 99.0 \\
				127 & 7 & 100.0 [96.3--100.0] & 99.0 [94.6--99.8] & 7.753 & 99.0 \\
				127 & 8 & 100.0 [96.3--100.0] & 100.0 [96.3--100.0] & 5.385 & 100.0 \\
				127 & 9 & 100.0 [96.3--100.0] & 100.0 [96.3--100.0] & 6.008 & 100.0 \\
				127 & 10 & 100.0 [96.3--100.0] & 100.0 [96.3--100.0] & 5.635 & 100.0 \\
				\bottomrule
		\end{tabular}}
	\end{wtable}
	At $w=31$, results are essentially indistinguishable from $w=29$
	(compare Table~\ref{tab:CRA_k1}'s $0.14$--$0.18$\,s average times): both
	primes need the same $q^*+2=6$ bits per key-matrix entry, so the model
	solved is the same size. At $w=127$, $q^*+2$ rises to $8$ bits, a third more key bits than at $w=31$, and CRA's average solve time rises by a factor of more than $20$ ($5.0$--$9.0$\,s against $0.19$--$0.23$\,s at $w=31$); Section~\ref{sec:milp} counts variables and does not predict this growth. Exact recovery remains at or above $99\%$ throughout; the only exceptions are two time-outs at $w=127$, one at $|\mathcal{O}|=6$ and one at $|\mathcal{O}|=7$, which are also the only solves that the solver did not certify optimal ($99.0\%$ certified versus $100.0\%$ everywhere else). This confirms that the $n=2$ results are not an artifact of $w=29$, at the computational cost of a wider bit representation.
	\section{Conclusions}\label{sec:conclusion}
	We have presented a complete mixed-integer linear programming framework for
	recovering the encryption key of a Hill cipher under both noiseless and
	corrupted observations.
	The framework includes an explicit MILP (P) with finite variable bounds, the relaxation (P$_0$) that NRA and CRA solve, formally defined auxiliary programs (FP) and (RFP), and proofs of termination and exact recovery for both NRA and CRA.
	Theorem~\ref{thm:corruptrecovery} is deterministic and needs no condition on the observed residual: whenever $2\kappa\leq d_{\min}(\Xobs)-1$, in particular under the Haar condition and the sparsity bound, $\hat{A}$ is the unique minimizer among all matrices, so the first solve of CRA returns it.
	Section~\ref{sec:results} measures this framework against its own guarantee. CRA recovers the key at $n=2$ in $99.8$--$100\%$ of trials, at $n=3$ in $96$--$98\%$ within $180$\,s, where every shortfall is a solver time-out, and at $n=4$ in at most $30\%$ within $300$\,s, while exhaustive subset decoding, which carries the same guarantee, returns $\hat{A}$ in every trial at $n=2,3,4$, two of them ties broken by its order of subsets, and is faster by more than two orders of magnitude (Section~\ref{sec:baseline}). Under English plaintext, beyond the sparsity bound and on Haar-violating instances at $n=2$, every trial in which the true key was the unique minimizer was recovered exactly (Sections~\ref{sec:plaintext}, \ref{sec:kappa_bound} and~\ref{sec:adversarial}); at $w=127$ two trials ended at the time limit (Section~\ref{sec:primes}); and a MIP start reduced CRA's solve times by a factor of $2.2$ to $4.7$ (Section~\ref{sec:warmstart}). Most of this robustness is explained by Theorem~\ref{thm:corruptrecovery} in its minimum-distance form: $99.8\%$ of the $\kappa=1$ trials of Table~\ref{tab:CRA_k1} and $179$ of the $180$ Haar-violating trials of Table~\ref{tab:adversarial} satisfy $2\kappa\leq d_{\min}(\Xobs)-1$, and the corruption sweep beyond the bound (Section~\ref{sec:kappa_bound}) is covered for random errors by Proposition~\ref{prop:random}, by which the key stays identifiable, with probability tending to one as more blocks are observed, up to a corrupted share of $\theta^*(2,29)\approx0.9966$ at $n=2$, against a share tending to $(1-1/w)/2\approx0.483$ for the deterministic radius (Corollary~\ref{cor:threshold} and Remark~\ref{rem:random}).
	\paragraph{Future work.}
	Several directions remain open. The exact Haar probability of Proposition~\ref{prop:haar_exact} rests on projective geometry that does not extend directly to $n\geq 3$, where an inclusion-exclusion argument over sub-matrices would be needed. Composite alphabets require a number-theoretic replacement for the determinant characterization of invertibility, since $\mathbb{Z}_w$ is then only a ring (Remark~\ref{rem:field_vs_ring}). On the computational side, the rapid growth in search effort from $n=2$ to $n=3$ and the lower exact-recovery rate at $n=4$ (Section~\ref{sec:baseline}) make a formulation of (P$_0$) with a nonzero linear-relaxation bound the main target, and it is open whether the inverse-matrix certificate of Section~\ref{sec:milp} makes the invertibility-constrained problem competitive with exhaustive subset decoding. The bound of Proposition~\ref{prop:random} exceeds $1$ at $\kappa=7$ of $|\mathcal{O}|=10$ blocks, where the simulation of Table~\ref{tab:kappa} still finds $\hat{A}$ to be the unique minimizer in $81.0\%$ of the instances; a sharper count at small $|\mathcal{O}|$, an analysis of random errors for structured rather than uniform plaintext, and a decoder that approaches the threshold of Corollary~\ref{cor:threshold} with fewer than $\binom{|\mathcal{O}|}{n}$ subset inversions are open. The affine cipher $F(x)=Ax+b\pmod{w}$ is a natural extension, obtained by adding $n(q^*+2)$ binary variables for $b$. Finally, the beyond-the-bound and adversarial checks of Sections~\ref{sec:kappa_bound} and~\ref{sec:adversarial} have not been combined with each other or with the warm start at $n=3$, and larger trial budgets would narrow the confidence intervals of the supplementary checks.

	\section*{Statements and Declarations}
	\subsection*{Use of AI Tools}
	During the preparation of this manuscript, the author used Claude
	(Anthropic) to assist with organizing the material and with drafting,
	editing, and formatting the text, under the author's direction and
	supervision throughout. The author reviewed and verified all AI-assisted
	content and takes full responsibility for the content of this
	publication.
	\subsection*{Funding}
	The author did not receive support from any organization for the submitted work.
	\subsection*{Competing Interests}
	The author has no competing interests to declare that are relevant to the content of this article.
	\subsection*{Data Availability}
	The code and the computational results supporting the findings of this study are available from the author upon request.
	
\end{document}